\documentclass[%
 reprint,
 amsmath,amssymb,
 aps,
 nofootinbib,
]{revtex4-2}

\usepackage{graphicx}%
\usepackage{dcolumn} %
\usepackage{bm}      %

\usepackage[dvipsnames]{xcolor}
\usepackage[caption=false]{subfig}
\usepackage{acro}

\DeclareAcronym{ode}{
  short = ODE,
  long = ordinary differential equation
}

\newcommand{\comment}[1]{}
\newcommand{\question}[1]{}

\renewcommand{\d}{\mathrm{d}}
\newcommand{\dg}[1]{\mathrm{d}^4{#1}\sqrt{-g}}

\newcommand{\Ebra}[1]{\left\langle#1\right\rangle}

\newcommand{\GB}{E}
\newcommand{\CC}{F}
\newcommand{\aA}{\mathcal{A}}

\newcommand{\AISETxx}[2]{{\Ebra{\hat{T}^{#1}_{#2}}^\mathrm{Ren.}_g}}
\newcommand{\AISET}{{\Ebra{\hat{T}_{\mu\nu}}^\mathrm{Ren.}_g}}
\newcommand{\clasT}{{T_{\mu\nu}}}
\newcommand{\clasTxx}[2]{{T^{#1}_{#2}}}
\newcommand{\TA}{A}
\newcommand{\TB}{B}
\newcommand{\TC}{C}

\newcommand{\AIEA}{S_{\aA}}

\newcommand{\SA}{S_{\TA}}
\newcommand{\SB}{S_{\TB}}
\newcommand{\SC}{S_{\TC}}

\newcommand{\gc}{\varphi} %
\newcommand{\rc}{\phi}    %
\newcommand{\mc}{\psi}    %
\newcommand{\ga}{\chi}    %
\newcommand{\ssc}{{\Phi}}    %

\newcommand{\rl}{\bar{r}}
\newcommand{\rs}{r_s}
\newcommand{\rhos}{\rho_s}

\newcommand{\lplanck}{\Lambda_P}

\newcommand{\agb}{a_{\GB}}
\newcommand{\acc}{a_{\CC}}
\newcommand{\bgb}{b_{\GB}}

\newcommand{\cbr}{c_{R}}
\newcommand{\bw}{b_\mathrm{W}}
\newcommand{\bwh}{\hat{b}_\mathrm{W}}

\newcommand{\br}{b_{R^2}}

\newcommand{\aqft}{\gamma}

\newcommand{\pan}{\Delta_4}

\newcommand{\dlogf}{\alpha}

\newcommand{\enodim}{\tilde{\epsilon}}
\newcommand{\pnodim}{\tilde{p}}
\newcommand{\hb}{\bar{h}}
\newcommand{\gcb}{\bar{\gc}}
\newcommand{\rcb}{\bar{\rc}}
\newcommand{\discon}[1]{\left[#1\right]_\Sigma}
\newcommand{\sing}[1]{{^\delta #1}}

\newcommand{\ctvii}{\mathcal{C}}
\newcommand{\qtvii}{q}
\newcommand{\ztvii}{z}
\newcommand{\wtvii}{\omega}
\newcommand{\utvii}{u}
\newcommand{\zonetvii}{\ztvii_1}

\begin{document}

\preprint{APS/123-QED}

\title{On the Riegert-Mottola-Mazur-Vaulin anomaly-induced effective action \\ in compact-star spacetimes with stellar boundary}

\author{Joachim Pomper}
\email{joachim.pomper@phd.unipi.it}
\affiliation{%
  Dipartimento di Fisica “Enrico Fermi”, Università di Pisa, Largo Bruno Pontecorvo 3, Pisa I-56127, Italy\\
 INFN, Sezione di Pisa, Largo Bruno Pontecorvo 3, Pisa I-56127, Italy\\
 SISSA, Via Bonomea 265, 34136 Trieste, Italy\\
 IFPU – Institute for Fundamental Physics of the Universe, Via Beirut 2, 34014 Trieste, Italy
}%

\date{\today} 

\begin{abstract}
We solve for the conformalon of the Riegert-Mottola-Mazur-Vaulin anomaly-induced effective action in the static background of a compact star with a stellar surface, modeled as Tolman VII spacetime. 
To deal with the irregular stellar boundary, we develop a weak formulation of the scalar field equations. 
By integrating the anomalous current, we derive an exact relation showing the incompatibility of a finite stress-energy tensor at the core and a fall-off to a constant value for the conformalon at infinity, extending existing results.
Showcasing several solution scenarios, we argue that conclusions about the vacuum state around horizonless compact objects within this anomaly-induced effective action approach are strongly dependent on the Weyl invariant sector of the theory. 
\end{abstract}

\maketitle

\section{Introduction}
  Relativistic quantum mechanics plays an important role in the physics of compact astrophysical objects. 
Fermi degeneracy pressure stabilizes white dwarfs against their own gravity, and the properties of dense, relativistic nuclear matter determine the structure of neutron stars. 
Less frequently studied phenomena in the context of compact objects are vacuum polarization effects \cite{Birrell:1982ix, Mukhanov:2007zz}.
However, such effects may stabilize compact objects made of perfect-fluid matter beyond the Buchdahl bound \cite{Arrechea:2021xkp, Arrechea:2023upd}. Furthermore, an analytic solution of the semiclassical Einstein equations for a perfect fluid of constant density was recently presented in \cite{Melella:2025tkh}.
Unfortunately, such explorations are impeded by the challenging computation of the renormalized stress-energy tensor of quantum fields on a generic spacetime, which is feasible only on a case-by-case basis. 
Anomaly-induced effective actions (AIEA) have been proposed \cite{Riegert:1984kt, Mazur:2001aa} as a method to approximate the quantum effective action of massless quantum fields on a generic spacetime by deriving an effective action which reproduces the anomalous (non-)conservation law of the dilatation current, whose non-conservation term is exactly given by the non-vanishing trace of the renormalized stress-energy tensor.
As the trace of the stress-energy tensor vanishes in the classical theory, this non-conservation phenomenon was termed the quantum trace anomaly or conformal anomaly \cite{Capper:1974ic, Capper:1975ig, Deser:1976yx}.
It can occur in any theory of massless or gauge fields on a classical background, owing to the absence of a regularization procedure for the path integral \cite{Fujikawa:1979ay,DUFF1977334,Ferrero:2023unz} that simultaneously preserves the gauge structure and the classical scaling symmetry of the theory.
The phenomenon has gained particular interest in curved spacetime quantum field theory \cite{Duff:1993wm} in non-rotating black-hole backgrounds, due to its close relation to Hawking radiation \cite{Christensen:1977jc, Balbinot:1999ri, Liu:2026wmw} and potential backreaction effects at spacetime horizons \cite{Arrechea:2019jgx, Arrechea:2024ajt, Mottola:2022tcn, Carballo-Rubio:2025eqy}.

Due to the infrared nature of the anomaly \cite{Frishman:1980dq, Giannotti:2008cv}, the quantum effective action obtained by integrating out massless quantum fields is typically non-local \cite{Mazur:2001aa}. 
In order to work with local degrees of freedom in the AIEA approach, at least one scalar field, called the conformalon \cite{Riegert:1984kt, Mazur:2001aa, Mottola:2006ew}, is introduced into the action. 
The stress-energy tensor of that field then approximates the renormalized stress-energy tensor of the integrated-out quantum fields in a curved spacetime background.
In curved spacetime, the definition of the vacuum state is ambiguous \cite{Mukhanov:2007zz}, and the choice of the quantum state for the calculation of the renormalized stress-energy tensor is encoded in the boundary conditions of the conformalon field \cite{Mottola:2006ew}. 
A particular strength of the effective action is thus that it parametrizes a manifold of admissible states of quantum fields on a curved spacetime background, whereas in a typical semiclassical computation, the state and the boundary conditions of the field must be fixed at the outset. 

Previous work \cite{Numajiri:2024qgh} has applied a version of this action to smooth, horizonless spacetimes, demonstrating that singularities at the origin are connected to a sufficiently fast fall-off of the solution at infinity. 
This led to difficulties in identifying the Boulware state among the investigated field configurations of the conformalon.  
We present the first application of the Riegert-Mottola-Mazur-Vaulin AIEA \cite{Riegert:1984kt, Mazur:2001aa, Mottola:2006ew} to a compact star with a stellar surface, with the main aim of assessing the robustness of this method for systems such as neutron stars or other compact objects formed by a dense concentration of matter.
We derive a weak formulation of the conformalon equation of motion, treating the scalar field and its stress-energy tensor in a distributional sense. 
This allows us to solve the higher-derivative equations despite the stellar boundary.
By integrating the resulting distributional current non-conservation law, we obtain a direct relation between the integrated squared Weyl curvature and the asymptotic behavior of the conformalon field. 
This relation shows that for any star-like background, the anomaly-induced stress-energy tensor diverges at the core if the field falls off to a constant value at infinity. 
Solving the equations numerically, we present different solutions, which describe different scenarios, among which we try to identify a Boulware-like state. 
With these numerical investigations, we determine the scales at which potential backreaction effects need to be taken into account and if they predict physically observable signatures. 
  \label{sec:introduction}

\section{Anomaly-induced effective actions of gravity}
  \label{sec:anomaly_induced_efts}
  We are interested in dealing with the semiclassical Einstein equations
\begin{equation} 
    \label{eq:semiclassical_einstein_equation}
    \frac{1}{\kappa} G_{\mu\nu}[g] =  \clasT+ \AISET\;
\end{equation}
in the anomaly-induced effective action approach, fixing the background metric to the one sourced by the classical stress-energy tensor $\clasT$ and approximating the renormalized stress-energy tensor  in that fixed background by the anomaly-induced stress-energy tensor,
\begin{equation}
    \AISET \approx -\frac{2}{\sqrt{-g}}\frac{\delta S^\mathrm{EFT}[g]}{\delta g^{\mu\nu}}\;.
\end{equation}
The local version of the effective action considered here is given in terms of two scalar fields \cite{Mottola:2006ew, Mottola:2016mpl} and can be written as
\begin{equation} \label{eq:anomaly_induced_eft}
    S^\mathrm{EFT}[g, \rc, \mc] = \AIEA[g,\rc, \mc] + S_{R^2}[g]\,
\end{equation}
where
\begin{align} 
    \label{eq:local_counterterm}
    S_{R^2}[g] 
    &= -\frac{{\br}}{12} \int \dg{x} R^2  
    \\
    \AIEA[g,\rc, \mc]  \nonumber
    &= \bgb \left(\frac{1}{2}\SA[g, \rc] 
    + \SB[g,\rc] - \aqft \SC[g,\rc]\right) 
    \\ 
    + \frac{\bw}{2(1-\aqft)^2}& \SA[g,\mc] 
    + \frac{\bw }{(1-\aqft)} \SC[g, \mc]\;,
\end{align}
and $\SA$, $\SB$, and $\SC$ are defined as follows:
\begin{align}
    \nonumber 
    \SA[g, \gc] 
    = 2\int &\dg{x} \left(
        R_{\mu\nu} 
        - \frac{R}{3}g_{\mu\nu}
        \right)
    \nabla^\mu\gc\nabla^\nu\gc  
    \\ 
    \label{eq:s_a}
    - \int &\dg{x} \;\Box\gc\Box \gc  
    \\
    \label{eq:s_b}
    \SB[g, \gc] 
    = \frac{1}{2}\int &\dg{x}\;\left(
        \GB -\frac{2}{3}\Box R
    \right) \gc
    \\
    \label{eq:s_c}
    \SC[g, \gc] 
    = \frac{1}{2}\int &\dg{x} \;\CC\, \gc \,.
\end{align}
Here we introduce the notation $\gc = \rc, \mc$ to denote either of the two scalar fields when no explicit distinction is required. 
The coefficients $\bgb$, $\aqft$ and $\br$ are real-valued and fixed by the trace anomaly\footnote{Care must be taken when comparing the form of the anomaly stated here with the literature. Our convention for $\br$ and $\aqft$ differs in its definition from the standard reference \cite{DUFF1977334}.}, determined by the underlying quantum field theory \cite{Hawking:1976ja,Dowker:1976zf, Brown:1977pq, Brown:1977sj, Christensen:1978yd}. 
\begin{align}
    -\frac{2g^{\mu\nu}}{\sqrt{-g}}\frac{\delta S^\mathrm{EFT}}{\delta g^{\mu\nu}} 
    &=\, g^{\mu\nu}\Ebra{T_{\mu\nu}}^\mathrm{Ren.}_g 
    =\frac{\aA[g]}{\sqrt{-g}}  
    \\
    \label{eq:anomaly_equation}
    \frac{\aA[g]}{\sqrt{-g}} := \bgb(\GB-\frac{2}{3}&\Box R) - \bgb\aqft\CC + \br \Box R\,, 
\end{align}
with $\GB$ the ``Euler invariant'' and $\CC = C_{\alpha \beta \gamma \lambda}C^{\alpha \beta \gamma \lambda}$ the contracted square of the Weyl-Tensor. 
\begin{align}
    \CC &= R^{\alpha \beta \gamma \lambda}R_{\alpha \beta \gamma \lambda} - 2 R^{\alpha\beta}R_{\alpha\beta} + \frac{1}{3}R^2 \\
    \GB &= R^{\alpha \beta \gamma \lambda}R_{\alpha \beta \gamma \lambda} - 4 R^{\alpha\beta}R_{\alpha\beta} + R^2
\end{align}
The terms proportional to $\bw$ taken together form a term invariant under local Weyl transformations, and it cannot be constrained by the anomaly, as its variational contribution to \eqref{eq:anomaly_equation} is zero.
These terms thus typically add an ambiguity to the effective action when working on a background that is not conformally flat. 
These terms allow us to introduce additional degrees of freedom, as is made explicit here. 

Based on scaling arguments \cite{Mazur:2001aa}, it has been shown that the anomaly selects terms that can have relevant effects at macroscopic scales. 
However, terms that are invariant under global scale transformations, such as Weyl-invariant terms or the action $S_{R^2}$, are argued to be only marginally relevant and require a case-by-case analysis.
The regularity conditions imposed on the background metric in the next section render the local counterterm \eqref{eq:local_counterterm} finite at the core, while it vanishes identically outside the star.
It therefore does not change any of the conclusions of this work and will be neglected henceforth. 
However, we  keep the  Weyl-invariant term with a flexible coefficient, as it is known that these terms can alter the behavior at infinity for black holes \cite{Arrechea:2024ajt, Liu:2025xfu}.

In particular, we will demonstrate that these terms affect physical conclusions.
The theory in \cite{Numajiri:2024qgh} uses a specific choice of this Weyl-invariant term, corresponding to $\bw = -\bgb \aqft^2 > 0$. 
This choice produces the two-field effective action in \cite{Mazur:2001aa, Mottola:2006ew}. 
The single-field effective action in \cite{Mottola:2016mpl, Mottola:2022tcn} corresponds to the case $\bw=0$.
The physical setup we are interested in for the following discussion is a compact object, similar to a neutron star. 
The massless field integrated out could be, for example, the photon field of the Standard Model. 
Instead, we choose to work with a fictitious free, conformally coupled scalar field. 
According to \cite{DUFF1977334}, we thus fix the constants to
\begin{equation}
    \bgb = -\frac{ \hbar c}{360 (4\pi)^2 }\,,\quad \aqft=3\,.
\end{equation}
This choice allows us to disentangle pure vacuum polarization effects from other potential physics. 
For the photon, for example, one would also need to think about effects from a finite electron mass or electromagnetic interactions with the matter making up the star, relevant towards the high-pressure core, where short-distance physics becomes increasingly important, even if the object as a whole is electrically neutral and non-rotating.

\subsection{Conformalon equations of motion}
Varying the action \eqref{eq:anomaly_induced_eft} with respect to the scalar fields yields their classical equations of motion
\begin{align}
    \label{eq:eom_relevant_conformalon}
    2\pan \rc &= -\aqft\CC + \left(\GB-\frac{2}{3}\Box R\right) 
    \\
    \label{eq:eom_marginal_conformalon}    
    2\pan \mc &= \left(1-\aqft\right)\CC \,.
\end{align}
Here, the differential operator $\pan$ denotes the four-dimensional Paneitz operator \cite{Paneitz_2008}
\begin{align} 
    \label{eq:paneitz_operator}
    \pan \gc 
    &= \Box^2\gc 
    + 2 G^{\mu\nu}\nabla_\mu \nabla_\nu\gc
    + \frac{1}{3}\nabla^\mu( R\nabla_\mu\gc) 
    \\
    &= \nabla^\mu \left(\nabla_\mu\nabla_\nu 
    + 2\left(R_{\mu\nu}
    -\frac{R}{3}g_{\mu\nu}\right)\right)\nabla^\nu\gc \, .
\end{align}
The current of the anomalously broken dilatation symmetry is given in terms of the field $\rc$ as  
\begin{equation} 
    \label{eq:dilatation_current}
    J_\mu^\mathrm{Dil.} 
    = \left(
        \nabla_\mu\nabla_\nu 
        + 2\left(R_{\mu\nu}
        -\frac{R}{3}g_{\mu\nu}\right)
    \right)\nabla^\nu\rc\,.
\end{equation}
The equation of motion \eqref{eq:eom_relevant_conformalon} can thus be interpreted as the anomalous (non-)conservation law of this current, and the field $\rc$ already incorporates the full information from the anomaly.
We thus term $\rc$ the relevant conformalon, while $\mc$, introduced through the Weyl-invariant term, is called the marginal conformalon. 
An analogous expression 
\begin{equation} 
    \label{eq:mc_current}
    J_\mu^\mathrm{\mc} 
    := \left(
        \nabla_\mu\nabla_\nu 
        + 2\left(R_{\mu\nu}
        -\frac{R}{3}g_{\mu\nu}\right)
    \right)\nabla^\nu\mc
\end{equation}
can be introduced for $\mc$; however, it is not related to a current of a global symmetry in the underlying QFT. 

\subsection{Anomaly-induced stress-energy tensor}
The anomaly-induced stress-energy tensor (AISET) can be written in terms of three tensors $\TA_{\mu\nu}[g,\gc,\gc]$, $\TB_{\mu\nu}[g,\gc]$, and $\TC_{\mu\nu}[g,\gc]$, which are obtained as variations of the action functionals \eqref{eq:s_a}--\eqref{eq:s_c}, for example:
\begin{equation}
    \TA_{\mu\nu}[g,\gc,\gc] 
    = -\frac{2}{\sqrt{-g}}\frac{\delta \SA[g,\gc]}{\delta g^{\mu\nu}}\;.
\end{equation} 
The general expressions for these tensors can be found in \cite{Mottola:2006ew}, where they have been studied in great detail.  
The AISET in the field basis $\gc = \rc,\mc$ is given by
\begin{align} 
    \nonumber
    &\AISET 
    = \bgb \left(
        \frac{1}{2}\TA_{\mu\nu} [g, \rc,\rc] 
        + \TB_{\mu\nu} [g,\rc] 
        - \aqft \TC_{\mu\nu} [g,\rc]
    \right)
    \\ 
    \label{eq:decomposition_of_aiset}
    & + \frac{\bw }{2(1-\aqft)^2} \TA_{\mu\nu}[g, \mc,\mc] 
    + \frac{\bw}{(1-\aqft)} \TC_{\mu\nu}[g, \mc]\;.
\end{align}
The explicit expressions for static, spherically symmetric spacetimes \eqref{eq:metric_genearl_form} are given in Appendix~\ref{app:aiset_explicit}.

\section{Conformalon in spherically symmetric backgrounds}
  \label{sec:conformalon_in_spherical_background}
  We start by deriving some general statements about the EOMs \eqref{eq:eom_relevant_conformalon} and \eqref{eq:eom_marginal_conformalon} for $\gc = \rc, \mc$ in a static, spherically symmetric metric background
\begin{equation}\label{eq:metric_genearl_form}
    \frac{\mathrm{d}s^2}{\rl^2} = -f(\rho)\mathrm{d}\tau^2 + \frac{\mathrm{d}\rho^2}{h(\rho)} + \rho^2\d \Omega^2\,
\end{equation}
in area coordinates, with $\d\Omega$ the solid angle, $\rho$ and $\tau$ dimensionless radial and time coordinates, and $\bar{r}$ the characteristic (length) scale of the background. 
Dividing the EOMs of the conformalon fields \eqref{eq:eom_relevant_conformalon} and \eqref{eq:eom_marginal_conformalon} by $2 h^2(\rho) \neq 0$ and plugging in the metric ansatz reduces them to inhomogeneous linear ODEs of the form
\begin{equation} \label{eq:eom_spherical_symmetry}
    \frac{\d^4 \gc}{\d \rho^4} + \sum_{k=1}^3 \frac{Q_{4-k}}{\rho^{4-k}} \frac{\d^k \gc}{\d \rho^k} = \frac{1}{2h^2}
    \left\{\begin{array}{l}
        \left(\GB-\frac{2}{3}\Box R\right) - \aqft\CC  \\
        \quad\\
        \left(1-\aqft\right)\CC 
        \end{array}\right.\,,
\end{equation}
with a singular point at the origin $\rho=0$. 
The coefficient functions $Q_k(\rho)$ are provided in Appendix~\ref{app:frobenius_analysis}, where it is shown that if we assume the following regularity conditions on the spacetime
\begin{align}
    \label{eq:regularity_condition_f}
    f(\rho) &= f_0 + f_2\rho^2 + f_4\rho^4 + f_5\rho^5 + \dots \\
    \label{eq:regularity_condition_h}
    h(\rho) &= \;1\, + h_2\rho^2 + h_4\rho^4 + h_5\rho^5 + \dots
\end{align} 
the most general solution of the differential equation allows a series expansion of the form 
\begin{equation} \label{eq:generic_ansatz_core}
    \gc(\rho) = \frac{\gc_{-1}}{\rho} + \gc_{0} + \gc_{1}\rho + \gc_2\rho^2 + \dots \,,
\end{equation}
where choosing the leading constants $\gc_{-1,0,1,2}$ corresponds to adding appropriate homogeneous solutions of the ODE.
This was also the ansatz used in \cite{Numajiri:2024qgh}, motivated by $\pan$ reducing to the biharmonic operator at the core. 
The chosen regularity conditions \eqref{eq:regularity_condition_f}-\eqref{eq:regularity_condition_h} guarantee a regular background spacetime ($h_0=1$, $f_1 = h_1 = 0$) for which the source term on the RHS of \eqref{eq:eom_spherical_symmetry} remains finite at the origin (the minimal condition is $ 2 h_3 f_0 = - 3 f_3$, but we set both to zero). 
The latter restriction is required due to the higher derivatives in the $\Box R$ term. 
Solutions of the TOV equations typically fall into this class, as long as the energy density at the core is of $\mathcal{C}^1$ regularity, forbidding a linear term in the Taylor expansion in $\rho$ around the core.  

\subsection{Asymptotic behavior at the core}
Expanding the expression for the AISET, provided in Appendix~\ref{app:aiset_explicit}, close to the core, using \eqref{eq:regularity_condition_f}, \eqref{eq:regularity_condition_h} and \eqref{eq:generic_ansatz_core}, immediately shows that an irregular conformalon field with $\gc_{-1} \neq 0$ leads to a $\sim \rho^{-6}$ divergence at the core. 
The subdominant irregular behavior is then controlled by the linear coefficient. For $\gc_{-1} = 0$ but $\gc_1 \neq 0$, and introducing $ \bwh := \bw\bgb^{-1}(1-\aqft)^{-2}$, the AISET is given by 
\begin{align}
    \nonumber
    \frac{2\rl^4}{\bgb}\AISETxx{0}{0}  &= -\frac{4}{\, {\rho}^{2}} \left( \rc_{1}^{2} + \bwh \mc_1^2 \right) + \mathcal{O}(\rho^{-1}) \, 
    \\ \label{eq:aiset_at_core}
    \frac{2\rl^4}{\bgb}\AISETxx{1}{1}  &= 
    -\frac{16 \,\rc_1}{3\rho^{3}} + \mathcal{O}(\rho^{-2}) \,
    \\ \nonumber
    \frac{2\rl^4}{\bgb}\AISETxx{2}{2}  &= \quad
    \frac{8 \,\rc_1}{3\rho^{3}} + \mathcal{O}(\rho^{-2}) \,
\end{align}
leading to a diverging pressure anisotropy at the core. 
Imposing $\gc_{-1} = 0 = \gc_1$ for both conformalon fields, one can show that the pressure anisotropy vanishes and the components of the AISET are finite at the core.
See Figure~\ref{fig:aiset_regular_at_core} for an illustration. 
The constant term $\gc_0$ can only contribute via 
\begin{equation}
    \TC_{\mu\nu} [g,\gc] = 
    -4 \nabla_\rho \nabla_\sigma\,\left( C_{(\mu\;\; \nu)}^{\;\;\rho \;\; \sigma} \gc \right)
    -2 C_{\mu\;\,\nu}^{\;\,\rho\;\,\sigma} R_{\rho\sigma}\gc\,,
\end{equation}
Thus, the AISET can be split into 
\begin{align}
    \AISET[\rc, \mc] 
        &= \AISET[\rc-\rc_0, \mc-\mc_0] \\  \nonumber 
        &- \aqft \bgb \TC_{\mu\nu} [g,\rc_0] 
         + \frac{\bw}{(1-\aqft)} \TC_{\mu\nu} [g,\mc_0] \,.%
\end{align}
This separates the contribution of the constant solution, which in general does not vanish at the core. 
However, its contribution is a multiple of the variation of a local, Weyl-invariant counterterm,
\begin{equation}
    \TC_{\mu\nu} [g,\gc_0]  = \frac{-2}{\sqrt{-g}}\frac{\delta }{\delta g^{\mu\nu}} \frac{\gc_0}{2}\int \dg{x} \CC \,.
\end{equation}
Thus, the constant value is essentially equivalent to adjusting a Weyl-invariant term. 

Ultimately, $\gc_0$ and $\gc_2$ control the precise values of the energy density and pressure for the regular solution at the core, but cannot themselves be constrained further by demanding regularity at the core.  

\subsection{Asymptotic behavior at infinity}
Next, let us investigate the asymptotic behavior of the AISET at infinity.
Assuming a compact energy distribution, by virtue of Birkhoff's theorem, we know the spacetime to be Schwarzschild far away from the center and the EOMs for the two conformalon fields $\rc$ and $\mc$ become identical. 
The solution to this equation can be obtained exactly by direct integration \cite{Mottola:2006ew}. The functions
\begin{align}
    \ssc_\infty(\rho) &= \frac{(\rho+\rhos)^2}{2\rhos^2} + \ln \left(\frac{\rho}{\rhos}\right)\,,\\
    \ssc_h(\rho)      &= \ln\left(1-\frac{\rhos}{\rho}\right)\,,\\
    \ssc_q(\rho)      &= \frac{2\ssc_h(\rho)}{3}-\frac{\ssc_\infty(\rho)\ssc_h(\rho)}{3}-\frac{\rho}{3\rhos} + \frac{2G(\rho)}{3}\,,
\end{align}
together with the constant function, form a fundamental system of solutions of the homogeneous fourth-order ODE. 
On a Schwarzschild background, the source terms of the inhomogeneous equations \eqref{eq:eom_relevant_conformalon} and \eqref{eq:eom_marginal_conformalon} reduce to the same expression and the equations become identical. 
A particular solution of the inhomogeneous system is given by
\begin{equation}
    \ssc_I = -\ln\left(\frac{\rho}{\rhos}\right) - \frac{\rho}{3\rhos} - \frac{2G(\rho)}{3} \,,
\end{equation}
where the auxiliary function $G$ is given by 
\begin{equation}
    \begin{aligned}
        G(\rho) &= \mathrm{Li_2}\left(\frac{\rhos}{\rho}\right)   - \frac{\rho(\rho+2\rhos)}{2\rhos^2}\ln \left(\frac{\rho}{\rhos}\right) \\
        & + \frac{\rho^2 + 2\rhos\rho-3\rhos^2}{2\rhos^2}\ln\left(\frac{\rho}{\rhos}-1\right) \,,
    \end{aligned}
\end{equation}
with $\mathrm{Li_2}$ the dilogarithm. 
The scale $\rhos = \rs/\rl$ is the rescaled Schwarzschild radius. 
The fundamental system is chosen such that each homogeneous solution has a distinct asymptotic behavior, so that the choice of constants in the general solution 
\begin{equation} 
    \label{eq:general_solution_at_infinity}
    \gc = 
    (1-\aqft) \ssc_I
    +\gc_\infty \ssc_\infty
    +\gc_q \ssc_q
    +\gc_h \ssc_h
    +\gc_c\;
\end{equation}
allows us to control the asymptotic behavior of the conformalon fields and of the AISET at infinity. 
The basis function $\ssc_\infty$ grows as $\sim \rho^2$ asymptotically and thus controls the leading-order divergent behavior at infinity. 
The sub-leading divergent behavior is controlled by $\ssc_q$, which grows linearly. 
Assuming $\gc_\infty = 0$, the asymptotic stress-energy tensor is given by
\begin{align}
    \nonumber 
    \frac{2\rl^4}{\bgb}\AISETxx{0}{0} 
    &= -\frac{\rho+\rho_s}{\rho^3 \rho_s^2}\left(
        \rc_q^2 
        + \bwh \mc_q^2 
    \right) 
    + \mathcal{O}(\rho^{-4})\,,
    \\ \nonumber
    \frac{2\rl^4}{\bgb}\AISETxx{1}{1} 
    &= \frac{\rho+\rho_s}{\rho^3\rho_s^2}\left(
        \rc_q^2 
        + \bwh \mc_q^2 
    \right) 
    + \frac{8\rc_q}{3\rho^3\rho_s}
    + \mathcal{O}(\rho^{-4})\;, 
    \\
    \frac{2\rl^4}{\bgb}\AISETxx{2}{2} 
    &= -\frac{4 \, {\rc_q}}{3 {\rho}^{3}\rho_s}  + \mathcal{O}(\rho^{-4})\,. 
    \label{eq:aiset_at_infty}
\end{align}
In order to avoid backreaction from the AISET at infinity, incompatible with asymptotic flatness, we need the stress-energy tensor to fall off sufficiently fast, i.e., $ \lim_{\rho \to\infty} \rho^3 T^\mu_\nu = 0$. 
Thus, we must in principle set $\gc_\infty=0=\gc_q$. 
In the two-field case, for which $\bw>0$, i.e., $\bwh<0$, it is possible to balance $\rc_q$ against $\mc_q$, such that the energy density falls off sufficiently fast \cite{Numajiri:2024qgh} as $\mathcal{O}(\rho^{-4})$.
The pressure in this state falls off as $\sim \rho^{-3}$, but results in a finite Komar mass integral, due to the fact that the remaining leading radial pressure component is minus twice the tangential component.
If $\gc_\infty = \gc_q = 0$, the energy density falls off as $\mathcal{O}(\rho^{-6})$.  
As the Schouten tensor vanishes on the Ricci-flat Schwarzschild background, the constant solution does not contribute to the stress-energy tensor outside the star. 

\subsection{Behavior at the star’s boundary} 

For spacetimes $\mathcal{M}$ of realistic compact objects, the metric $g$ is not arbitrarily smooth, and the regions of lower regularity are confined to a hypersurface $\Sigma$, such as the boundary of the compact star. 
In order to solve the fourth-order ODE, we must impose regularity conditions on the solutions of the field equations, especially considering the behavior at the boundary surface. 
Since the field equations follow from a variational principle of the effective action, it is natural to recast the ODE in weak form using tensor distribution theory \cite{Steinbauer:2006qi, Steinbauer:2008gn, Reina_2016}. 
We start from the variaton of the action, with $\delta \gc$ an arbitrary smooth test function.  
\begin{equation} 
    \label{eq:weak_sense_conformalon_equation}     
    \int_\mathcal{M} \dg{x} \left(
        \pan \gc - \agb \GB - \acc \CC - \cbr \Box R 
    \right)\delta \gc = 0
\end{equation}    
The field-specific values of the coefficients are summarized in Table~\ref{tab:conformalon_eom_coefficients}.
If we assume the integrant to be continuous, we would get back the equation of motion, however, we instead only require the integrand to be at most a locally integrable function. 
As we will see, the regularity of the metric imposes regularity conditions on the conformalon field.

As the irregularity is confined to a timelike hypersurface $\Sigma$, we quantify it by introducing the discontinuity
\begin{equation}
    \discon{T^{\mu\dots}_{\nu\dots}(x)} 
    := \lim_{\lambda\to 0^+} T^{\mu\dots}_{\nu\dots}(\Gamma_x(\lambda)) 
    - T^{\mu \dots}_{\nu \dots}(\Gamma_x(-\lambda)), 
\end{equation}
at any point $x\in\Sigma$. Here, $\Gamma_x(\lambda)$ is any curve passing through the hypersurface at $x=\Gamma_x(0)$. 
If the background metric $g$ is smooth everywhere except at the boundary and satisfies the second Darmois--Israel--Lanczos junction condition \cite{Israel1966, MMars_1993} with a vanishing surface stress-energy tensor, the quantities $\GB$ and $\CC$ can at most exhibit a jump discontinuity at the stellar boundary. 
To develop a useful weak formulation of the equations, we first split the spacetime $\mathcal{M}$ into the interior $\mathcal{M}_-$ and the exterior $\mathcal{M}_+$ of the stellar surface. 
We assume $\gc$ to be smooth on $\mathcal{M}_\pm$, and define the current 
\begin{align} \label{eq:cont_current}
    J_\mu :=& J_\mu^\mathrm{Dil. / \mc} - \cbr \nabla_\mu R \\
    =& \nabla_\mu \left(\Box \gc - \cbr R\right) +  2\left(R_{\mu\nu}-\frac{R}{3}g_{\mu\nu}\right)\nabla^\nu\gc\,, \nonumber
\end{align}
Using \eqref{eq:eom_relevant_conformalon} or \eqref{eq:eom_marginal_conformalon} to express the equations of motion as current-divergence equations, we apply Stokes' theorem twice on $\mathcal{M}_\pm$ individually to roll over the derivatives onto the test functions. 
As we focus on the boundary behavior, we may define test functions $\delta \gc$ that vanish at infinity as well as at the origin. 
We obtain a weak-sense formulation of \eqref{eq:weak_sense_conformalon_equation}, neglecting boundary contributions $\rho \to 0$ and $\rho\to \infty$ due to our choice of test functions:  
\begin{align*}
    0 &= \int_{\mathcal{M}_+ \cup \mathcal{M}_-} \dg{x} \left(\Box \gc - \cbr R\right)\Box \delta \gc \\
      &-\int_{\mathcal{M}_+ \cup \mathcal{M}_-} \dg{x}\, 2\left(R_{\mu\nu}-\frac{R}{3}g_{\mu\nu}\right)\nabla^\nu\gc \left(\nabla^\mu\delta\gc \right) \nonumber \\
      &- \int_{\mathcal{M}_+ \cup \mathcal{M}_-} \dg{x} \left(\agb \GB + \acc \CC\right)\delta\gc \\  
      &+ \int_\Sigma \left( \discon{J_\mu} \delta \gc   - \discon{\Box \gc - \cbr R} 
      \left(\nabla_\mu \delta \gc\right) \right)\d \Sigma^\mu
\end{align*} 
The choice that the test functions vanish at $\rho=0$ artificially excises the origin, allowing us to choose the value of the conformalon field as a free boundary condition. 
However, this point is a regular point of the background spacetime for star-like objects, and there is no need to excise that point. 
We come back to that later on and present an alternative formulation of the weak equation in Appendix~\ref{app:alternative_weak_formulation}.
\begin{table}[t]
    \caption{Coefficients in the general parametrization of the conformalon equation of motion \eqref{eq:weak_sense_conformalon_equation}.}
    \label{tab:conformalon_eom_coefficients}
    \renewcommand{\arraystretch}{1.35}
    \setlength{\tabcolsep}{12pt}
    \begin{ruledtabular}
        \begin{tabular}{c c c c}
            Field $\gc$ & $\agb$ & $\acc$ & $\cbr$ \\\hline
            $\rc$ & $1/2$ & $-\aqft/2$ & $-1/3$ \\
            $\mc$ & $0$ & $(1-\aqft)/2$ & $0$
        \end{tabular}
    \end{ruledtabular}
\end{table}

If we impose $\gc$ to be smooth on $\mathcal{M}_\pm$ and $\mathcal{C}^1(\mathcal{M})$ overall, this equation is satisfied by a smooth solution of the EOM on $\mathcal{M}_\pm$ and demanding the following matching conditions for the conformalon across the boundary hypersurface:
\begin{align}
    \label{eq:conformal_matching_conditions_1}
    \discon{\gc} = 0 \quad
    \discon{\partial_\mu\gc} = 0 \quad
    \discon{\Box\gc} = \cbr\discon{R} \\
    \label{eq:conformal_matching_conditions_2}
    \discon{n^\mu\partial_\mu \left(\Box\gc - \cbr R\right)} = 
    2n^\mu\discon{\frac{R}{3} g_{\mu\nu} - R_{\mu\nu}}\partial^\nu \gc
\end{align}
These conditions were partially presented in \cite{Numajiri:2024qgh}, with the weak formulation putting them on a firm footing. 
We note explicitly that \eqref{eq:conformal_matching_conditions_2} expresses the continuity of the current \eqref{eq:cont_current} across $\Sigma$, which will become important later. 
For the practical application to the spherically symmetric spacetime of a star with a stellar boundary $\Sigma$, let us specialize to the metric \eqref{eq:metric_genearl_form}.
We may identify $\lambda = \rho-1$ and consider radial paths piercing the hypersurface $\Sigma$, specified by $\rho = 1$. 
Introducing the logarithmic derivative $\dlogf = (\ln f)^\prime$, the junction conditions of the background metric then manifest as
\begin{equation} 
    \label{eq:israel_junction}
    \discon{f} = 0\,,\quad\discon{h} = 0\,,\quad\discon{\dlogf} = 0\,.
\end{equation}
The conditions on $h$ and $\dlogf$ are direct consequences of the vanishing surface stress tensor, while the continuity of $f$ ensures that the induced metric on the boundary is well defined.
In order to analyze the conditions imposed on the conformalon by the background metric, let us recall the TOV equations satisfied by the background metric. 
\begin{align} 
    \label{eq:tov_1}
    \frac{\d h}{\d \rho} &= - \rho\enodim  + \frac{1-h }{\rho}\\ 
    \label{eq:tov_2}
    \frac{\d \pnodim}{\d \rho} &= -\frac{\pnodim+\enodim}{2}\dlogf\\
    \label{eq:tov_3}
    \dlogf &= \frac{\rho^2 \pnodim + 1-h }{\rho h }
\end{align}
Here, we introduce the dimensionless pressure $\pnodim  = \rl^2 \kappa \clasTxx{1}{1}$ and energy density $\enodim  = -\rl^2 \kappa  \clasTxx{0}{0}$, which source the classical background, assuming isotropic classical pressures, i.e., $\clasTxx{1}{1} = \clasTxx{2}{2} = \clasTxx{3}{3}$. 
It follows from Einstein’s equations that $\rl^2 R = \enodim - 3\pnodim$. 
Now, one can use the TOV equations to reduce every $k$-th derivative of the metric functions to a rational function in $\pnodim$, $h$ and $\enodim^{(k)}$, with every denominator a polynomial in $\rho$ and $h$ only.   
Using $\pnodim(1)=0$, we can determine the discontinuities 
\begin{align*} 
    \discon{h^\prime} &= - \discon{\enodim}\,, \quad\;
    \discon{h^{\prime\prime}} = - \discon{\enodim^\prime}\,, \quad 
    \discon{\dlogf^\prime} = \frac{\hb+1}{2\hb^2}\discon{\enodim} \nonumber\\ %
    \discon{\dlogf^{\prime\prime}} &= \
    \frac{\hb+1}{2\hb^2}\discon{\enodim^\prime} + \frac{7\hb^2-6\hb-9}{4\hb^3}\discon{\enodim} + \frac{3(\hb+1)}{4\hb^3}\discon{\enodim^2}\,,
\end{align*}
where $\hb = h(1)$. We further define $\gcb^{(k)} = \gc^{(k)}(1)$. 
Combining these results, we reduce the third equation in \eqref{eq:conformal_matching_conditions_1} to
\begin{equation}\label{eq:conformalon_d2_matching}
    \discon{\gc^{\prime\prime}} = \frac{2\cbr+\gcb^\prime}{2\hb} \discon{\enodim}\,.
\end{equation}
Discontinuities in the conformalon are a response to rapid changes in the classical energy density.
This can be understood as sensitivity to physics at different scales, as is evident from the higher-derivative structure of the scalar field.
The classical metric is relatively insensitive to the rate of change of the energy density at the boundary, whereas the conformalon is sensitive to it. 
We comment on this further in Appendix~\ref{app:matching_condition_proof}; however, it is important to note that the regularity of $\enodim$ controls the discontinuities of the derivatives of $\gc$. 
A condition for the third derivative $\gc^{\prime\prime\prime}$ can be derived from \eqref{eq:conformal_matching_conditions_2}.
\begin{align}\label{eq:conformalon_d3_matching}
    \discon{\gc^{\prime\prime\prime}} 
    &= \frac{2\cbr + \gcb^{\prime}}{2\hb}\discon{\enodim^\prime}
    + \frac{3}{2\hb} \discon{\enodim\gc^{\prime\prime}} \\ \nonumber
    &- \left(
        \frac{3\hb+1}{2\hb^2}\cbr
        + \frac{9-11\hb}{12\hb^2}\gcb^\prime
    \right)\discon{\enodim}
\end{align}

\subsection{Integrated current law}

Before proceeding to solve the ordinary differential equation \eqref{eq:eom_spherical_symmetry} numerically, we need to discuss the existence of regular solutions, as the requirements for such a solution impose too many boundary conditions on the problem and overconstrain the equation. 
Extending the argument in \cite{Numajiri:2024qgh}, one can show that the solution's regularity at the core is tied to its fall-off at infinity, using an integrated current law.  

To see this, we first notice that the matching conditions \eqref{eq:conformal_matching_conditions_1} and \eqref{eq:conformal_matching_conditions_2} guarantee that the current $J_\mu$, defined in \eqref{eq:cont_current}, is continuous on the whole spacetime, with a piecewise continuous divergence $\nabla_\mu J^\mu$ whose discontinuity is located along the boundary of the star. 
Using the expression \eqref{eq:dilatation_current} for the dilatation current (or alternatively \eqref{eq:mc_current} for $J^\mc_\mu$), one can show that 
\begin{align}
    \label{eq:flux_at_core}
    \lim_{\rho\to 0} \rho^2 J_r &= - \frac{2}{\rl^3}\left(\gc_1 +  \frac{f_2-f_0h_2}{2f_0}\gc_{-1}\right)\\
    \lim_{\rho\to \infty} \rho^2 J_r &= \frac{\gc_q}{\rho_s\rl^3}\,.
\end{align}
However, from \eqref{eq:eom_relevant_conformalon} it follows that 
\begin{equation}
    \nabla_\mu J^\mu = \agb \GB + \acc \CC\,.
\end{equation}
Integrating the divergence law, using Stokes’ theorem piecewise on the interior and exterior, and invoking the junction conditions \eqref{eq:israel_junction} for the metric, one can establish a direct connection between the asymptotic values of the currents
\begin{align*}
    \lim_{\rho\to \infty} \rho^2 J_r - \sqrt{f_0}\lim_{\rho\to 0} \rho^2 J_r = \acc\rl \int_0^\infty \rho^2 \CC(\rho) \sqrt{\frac{f(\rho)}{h(\rho)}} \mathrm{d}\rho\,.
\end{align*}
Here, we used that $\sqrt{-g} \GB = -4 ((h-1)\sqrt{h}\dlogf)^\prime$ is a total divergence. Using the junction conditions \eqref{eq:israel_junction} of the metric, as well as $h(0)=1$ and $\lim_{\rho\to\infty}\dlogf = 0$, one can show that the volume integral over $\GB$ vanishes. 
The integral over $\CC$ can likewise be split into interior and exterior parts, and the exterior part can be evaluated analytically:
\begin{equation}
    \rl^4 \int_1^\infty \rho^2 \CC(\rho) \sqrt{\frac{f(\rho)}{h(\rho)}} \mathrm{d}\rho =
    \int_1^\infty \frac{48 \ctvii^2}{\rho^4} \mathrm{d}\rho = 16 \ctvii^2
\end{equation} 
For generic static, spherically symmetric spacetimes, the integral over the interior part of the spacetime $\mathcal{M}_-$ becomes 
\begin{equation}
    \mathcal{I}_{\mathcal{M}_-} := \frac{\rl^4}{2} \int_0^1 \rho^2 \CC(\rho) \sqrt{\frac{f(\rho)}{h(\rho)}} \mathrm{d}\rho \geq 0 \,.
\end{equation}
Fixing $\gc_{-1} = 0$ determines the linear relation between $\gc_{1}$ and $\gc_{q}$,
\begin{equation} \label{eq:varphi_1_q_relation}
    \sqrt{f_0}\gc_1 +  \frac{\gc_q}{2\rho_s} = \acc \left(\mathcal{I}_{\mathcal{M}_-} + 8 \ctvii^2\right) \neq 0\,,
\end{equation}
which proves that, in the single-field case ($\bw = 0$), a globally regular solution is impossible, as $\gc_{-1} = \gc_{1} = \gc_{q} = 0$ would be required for such a solution. 
The subtleties of the two-field case and the role of the Weyl-invariant sector will be discussed in more detail below.
Another special case is the constant-density star, whose interior is conformally flat, thus $\mathcal{I}_{\mathcal{M}_-} = 0$ for this solution.
For compactness below the Buchdahl bound, the constant-density star possesses a timelike stellar surface with a vanishing surface layer, so the above matching conditions can be applied.
The constant-density star thus gives an intuition for the scale of the coefficients and provides a lower bound in magnitude for spacetimes of relativistic, horizonless compact objects. 
This example demonstrates that the absolute values of the coefficients are of order one at compactness values typical of neutron stars. 
For an illustrative example     see Figure~\ref{fig:q-values} and \ref{fig:one-values}. 

\section{Results: Numerical solutions}
  \label{sec:numerical_results}  
  In the following, we solve the equations of motion, using, as the background spacetime, the TolmanVII solution \cite{Tolman:1939jz}  as an analytic approximation to a static neutron star, which allows us to control the behavior of the energy density at the boundary exactly.
We solve for solutions regular at the core and determine the scale at which backreaction at infinity becomes relevant. We explicitly display the behavior of the AISET for these solutions.
We further solve for a solution regular at infinity to determine the cutoff scale close to the core at which the anomaly-induced pressures become comparable to the classical ones. 
Using the constant-density star approximation, we extend these calculations into the Newtonian weak-field regime of gravity. 

\subsection{Background spacetime: Tolman VII}
\label{sec:tolman_solution}
\begin{figure}[t]
    \centering
    \includegraphics[width=\linewidth]{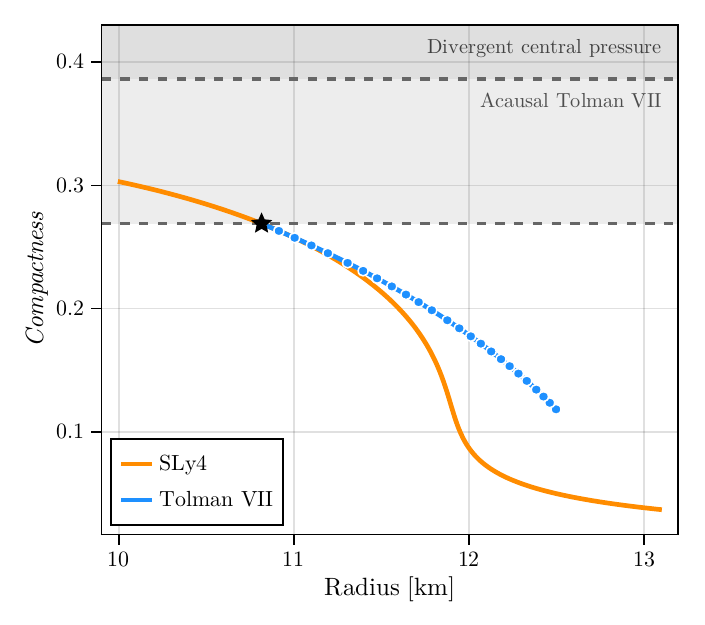}
    \caption{Compactness-radius relations for Tolman VII ($\mu=1$, blue) and SLy4 with a BPS crust (orange). The shaded regions indicate the Tolman VII causality and finite-pressure thresholds. The star marks the SLy4 solution with $\ctvii=0.269$, just below the causality threshold. It is given by $M = 1.97M_\odot, \rl = 10.82\,\mathrm{km}$.}
    \label{fig:tolman_vii_compactness_radius}
\end{figure}

\begin{figure}[t]
    \centering
    \includegraphics[width=\linewidth]{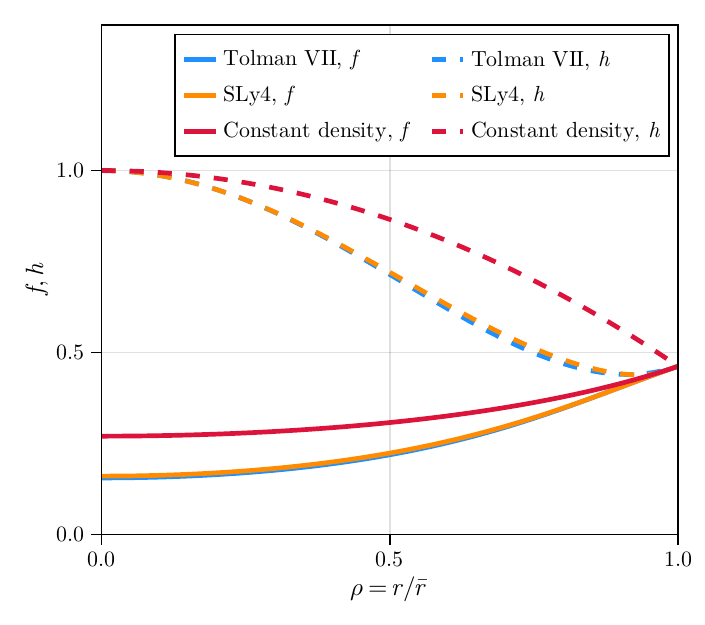}
    \caption{Interior metric functions $f$ (solid) and $h$ (dashed) for the Tolman VII ($\mu=1$, blue), constant-density star ($\mu=0$, red) and SLy4 (orange) reference models at $\ctvii=0.269$, just below the causality threshold shown in Figure~\ref{fig:tolman_vii_compactness_radius}, as functions of $\rho=r/\rl$. The quadratic density profile is a good approximation, as was already noted in \cite{Lattimer:2000nx}.}
    \label{fig:tolman_vii_metric_profiles}
\end{figure}

Let us start by discussing the background spacetime on which we evaluate the equations.  
In order to avoid complications with higher derivatives of the metric functions, we consider the Tolman VII metric \cite{Tolman:1939jz}, which approximates a non-rotating, static, cold $(T=0)$ neutron star reasonably well, as demonstrated in Figures~\ref{fig:tolman_vii_compactness_radius} and~\ref{fig:tolman_vii_metric_profiles}.
The Tolman VII solution is an exact solution to Einstein's field equations
for a quadratic energy density profile
\begin{equation}
    \label{eq:tolmanvii_energy_density}
    \epsilon(\rho) = \left\{
        \begin{array}{ll}
            \epsilon_c(1-\mu\rho^2) & \text{if }\rho\leq1\\
            0                       & \text{if }\rho>1
        \end{array}
    \right.,
    \;\;
    \epsilon_c = \frac{30 \ctvii \,\rl^{-2}}{\kappa (5-3\mu)}\,.
\end{equation}
Here, $\ctvii$ is the compactness and $\epsilon_c$ the energy density at the core of the star. 
The self-boundedness parameter $\mu$ \cite{Raghoonundun:2015wga, Raghoonundun:2016cun} determines the jump in the energy density at the boundary $\rho = 1$ of the star. 
For a realistic model of a neutron star, typically $\mu = 1-\varepsilon$ with $\varepsilon = \mathcal{O}(10^{-12})$ \cite{Neary:2001ai}. In the following, we choose $\mu = 1$, for which $\epsilon(1) = 0$, as this simplifies the irregularity of the conformalon at the boundary. 

We now recapitulate the properties of the Tolman VII solution. 
For $\rho>1$, the solution is the exterior Schwarzschild solution. 
Integrating the energy density yields 
\begin{equation}
    h(\rho) = 1- 2 \ctvii \rho^2\frac{5-3\mu\rho^2}{5-3\mu} \,,
\end{equation} 
which connects continuously to the Schwarzschild metric function at $\rho = 1$. 
Solving Einstein's equations for an isotropic, spherically symmetric perfect fluid with density \eqref{eq:tolmanvii_energy_density} following \cite{Mehra_1966}, one can express the metric function $f$ as 
\begin{equation}
    f(\rho) = (1-2\ctvii)\left(\frac{\sin(\ztvii(\rho))}{\sin(\ztvii(1))}\right)^2\,,
\end{equation}
with the auxiliary coordinate
\begin{equation}
    \ztvii(\rho) = \zonetvii + \frac{1}{2}\ln\left(\frac{\sqrt{h(\rho)} + \qtvii\left(\rho^2-\frac{5}{6\mu}\right)}{\sqrt{h(1)} + \qtvii\left(1-\frac{5}{6\mu}\right)}\right) \;,
\end{equation}
where the integration constant $\zonetvii = \ztvii(1)$ is fixed by requiring that the pressure vanishes at the boundary of the star. 
The constant $\qtvii$ is defined as 
\begin{equation}
    \qtvii = \sqrt{\frac{6\mu \ctvii}{5-3\mu}}\;.
\end{equation} 
With $\dlogf = (\ln f)^\prime$ as before, the TOV equations provide an expression for the pressure
\begin{equation} \label{eq:tolmanvii_pressure}
    \rl^2\kappa p(\rho) = \frac{h-1}{\rho^2} + \frac{h(\rho) \dlogf(\rho)}{\rho}\;.  
\end{equation}
The logarithmic derivative of $f$ has a simple product form:
\begin{align}
    \dlogf(\rho) =& 2\wtvii(\rho) \utvii(\rho)\;, \\
    \wtvii(\rho) = \ztvii^\prime = \frac{\qtvii\rho}{\sqrt{h(\rho)}} ,\quad&\quad
    \utvii(\rho) = \frac{\cos(\ztvii(\rho))}{\sin(\ztvii(\rho))}\;,
\end{align}
which is very convenient for evaluating higher-derivative expressions of the form $f^{(k)}/f$. 
It also immediately provides the value of the remaining constant $\zonetvii$ by requiring the pressure to vanish at the boundary:
\begin{equation}
    \zonetvii = \arctan\left(\frac{\qtvii\, \sqrt{h(1)}}{\ctvii}\right)\,.
\end{equation}
For $\mu = 1$, the metric functions $f$ and $h$, as well as their first derivatives, are continuous across the boundary of the star, 
with the quantities $p$, $h$ and $\dlogf$ all of the same regularity. 
The first discontinuity appears in the second derivatives of $h$ and $\dlogf$:
\begin{align}
    \discon{\dlogf^{\prime\prime}} 
    &= \frac{30\ctvii(1-\ctvii)}{(2 \ctvii - 1)^2}  \,>0\,,\\
    \discon{h^{\prime\prime}} 
    &= -30\ctvii \quad\quad\quad < 0\,.
\end{align}
Using the expression \eqref{eq:tolmanvii_pressure} for the pressure, one can show that for $\ctvii<0.386$, the pressure stays finite throughout the star \cite{Lattimer:2000nx}.
This point is determined by the first zero of $\sin\ztvii(0)$ in $\ctvii$.   
The analytic expressions for energy density and pressure further allow us to calculate a critical compactness of $0.2698$, below which the speed of sound remains subluminal throughout the star \cite{Lattimer:2000nx}. 

In Figures~\ref{fig:tolman_vii_compactness_radius} and~\ref{fig:tolman_vii_metric_profiles}, we compare, respectively, the compactness-radius relation and the metric functions of the Tolman VII model with those of a neutron star described by the SLy4 EOS \cite{chaba1995, Danielewicz:2008cm, Gulminelli:2015csa} with a Baym--Pethick--Sutherland (BPS) crust \cite{Baym:1971pw}. 
To calculate the compactness-radius relation for the Tolman VII solution in Figure~\ref{fig:tolman_vii_compactness_radius}, we choose a Tolman VII solution just below the causality threshold, whose mass and radius coincide with those of a SLy4 neutron star, i.e., with the SLy4 solution with compactness $\ctvii=0.269$. This solution is given by $M = 1.97M_\odot, \rl = 10.82\,\mathrm{km}$, marked as a star in Figure~\ref{fig:tolman_vii_compactness_radius}.
We choose this mass and radius for the Tolman VII solution (with $\mu=1$) and invert the analytic form \eqref{eq:tolmanvii_pressure} of the pressure to get $\rho = \rho(\pnodim)$ inside the star. 
Using \eqref{eq:tolmanvii_pressure} we obtain an expression for the energy density $\enodim(\pnodim)$, determining an EOS, which reproduces the corresponding analytic solution when inserted into the TOV equations.
The compactness-radius relation for the Tolman VII solution depicted in Figure~\ref{fig:tolman_vii_compactness_radius} is then obtained from this equation of state. %
The series of blue points in Figure~\ref{fig:tolman_vii_compactness_radius} defines the parameters for Tolman VII background spacetimes with varying compactness on which we will evaluate the conformalon equation numerically in the following sections. 
If a single representative estimate is required, we always use this Tolman VII solution with $\ctvii=0.269$.

The constant-density star is contained in the Tolman VII family as the limit $\mu\to 0$ \cite{Raghoonundun:2015wga}.
In this limit, the energy density \eqref{eq:tolmanvii_energy_density} is constant inside the star, $\epsilon = \epsilon_c = 6\ctvii\,\rl^{-2}/\kappa$, and the radial metric function reduces to $h(\rho) = 1-2\ctvii\rho^2$.
Since $\qtvii\to 0$, both $\ztvii(\rho)$ and $\zonetvii$ vanish. To evaluate $f$ in this limit, we expand the logarithm in the auxiliary coordinate and the arctangent in $\zonetvii$ to leading order
\begin{equation*}
    \ztvii(\rho) \simeq \frac{\qtvii\sqrt{h(1)}}{\ctvii} + \frac{3\mu}{5\qtvii}\left(\sqrt{h(1)}-\sqrt{h(\rho)}\right) \xrightarrow{\mu \to 0} 0 \;.
\end{equation*}
The ratio of sines in $f$ then becomes the ratio of their arguments, and one recovers the Schwarzschild interior solution
\begin{equation} 
    \label{eq:f_constant_density}
    f(\rho) = \frac{1}{4}\left(3\sqrt{1-2\ctvii} - \sqrt{1-2\ctvii\rho^2}\right)^2\,.
\end{equation}
Below the Buchdahl bound, $\ctvii < 4/9$, this describes a star with $f(0) > 0$ and finite central pressure; at $\ctvii = 4/9$, $f(0)$ vanishes and the central pressure diverges.
In contrast to the case $\mu = 1$, the energy density jumps by $\epsilon_c$ at the stellar surface, so that $h^\prime$ and $\dlogf^\prime$ are discontinuous there and, by \eqref{eq:conformalon_d2_matching}, so is the second derivative of the conformalon.
Furthermore, the speed of sound is not subluminal throughout the star. 
The interior of the constant-density star is conformally flat, $\CC = 0$, which makes it a useful reference case for the integrated current law of Section~\ref{sec:conformalon_in_spherical_background}.

\subsection{Numerical procedure}

We proceed by solving the ordinary differential equation \eqref{eq:eom_spherical_symmetry} numerically for Tolman VII backgrounds of varying compactness.
For the numerical implementation, we introduce an auxiliary field $\ga_\gc = \rho \gc$, removing the singular behavior at $\rho=0$. 
The ordinary differential equation for $\ga_\gc$ is regular and given by 
\begin{equation} \label{eq:auxiliary_eom_formulation}
    \frac{\d^4 \ga}{\d \rho^4} + \sum_{k=0}^3 \frac{W_{4-k}}{\rho^{4-k}} \frac{\d^k \ga}{\d \rho^k} = \frac{\rho}{2h^2}
    \left\{\begin{array}{l}
        \left(\GB-\frac{2}{3}\Box R\right) - \aqft\CC  \\
        \quad\\
        \left(1-\aqft\right)\CC 
        \end{array}\right.\,,
\end{equation}
where
\begin{align*}
    W_1 &=    Q_1 -  4 \\ 
    W_2 &= -3 Q_1 +  Q_2 + 12 \\
    W_3 &=  6 Q_1 -2 Q_2 + Q_3 - 24 \\
    W_4 &= -6 Q_1 +2 Q_2 - Q_3 + 24\,.
\end{align*}
The coefficient functions $W_i$ can be implemented on a computer such that cancellation errors and numerical instabilities close to the core are avoided for any spacetime satisfying the regularity conditions \eqref{eq:regularity_condition_f} and \eqref{eq:regularity_condition_h}. 
As the solution outside the star is analytically known, the equation is solved inside the star by forward integration of the \ac{ode} from the boundary of the star to the core via a fourth-order Runge-Kutta method.
The initial conditions at the boundary can be chosen by matching a general solution of the \ac{ode} outside the star across its boundary, using the matching conditions \eqref{eq:conformal_matching_conditions_1} and \eqref{eq:conformal_matching_conditions_2}. 
In order to enforce a distinct behavior at the core, we use the fact that the coefficients $(\gc_{-1}, \gc_0, \gc_1, \gc_2)$ at the core and $(\gc_\infty, \gc_q, \gc_h, \gc_c)$ at infinity must be related by an affine map, due to the linearity of the \ac{ode}.
The affine map can be determined by solving the (in)homogeneous \ac{ode} five times for different initial conditions that select each (in)homogeneous solution at infinity, and extracting the corresponding coefficients at the core from the auxiliary solution $\ga_\gc$ via
\begin{equation*}
    \gc_{-1} 
    = \ga_\gc(0),\;\;\gc_{0}
    =\ga_\gc^\prime(0), \;\;\gc_1
    =\frac{\ga_\gc^{\prime\prime}(0)}{2}, \;\;\gc_2
    =\frac{\ga_\gc^{\prime\prime\prime}(0)}{6}\,.
\end{equation*}
Solving the resulting linear system of equations then allows us to select a general solution outside the star via \eqref{eq:general_solution_at_infinity}. Matching this solution across the boundary via \eqref{eq:conformal_matching_conditions_1} and \eqref{eq:conformal_matching_conditions_2} provides initial conditions at $\rho=1$ that yield the desired asymptotic behavior at the core. 

\subsection{Solutions with constant conformalon at infinity}

First, we are interested in finding a solution with a conformalon field falling off to a constant value at infinity. 
As this also results in the fastest fall-off of the stress-energy tensor, this is the natural candidate for a Boulware-like state \cite{Boulware:1974dm}, which behaves locally like the Minkowski vacuum infinitely far away from the star. 
This state is the typically assumed behavior of the vacuum around a horizonless compact object.

\begin{figure}[t]
    \centering
    \includegraphics[width=\linewidth]{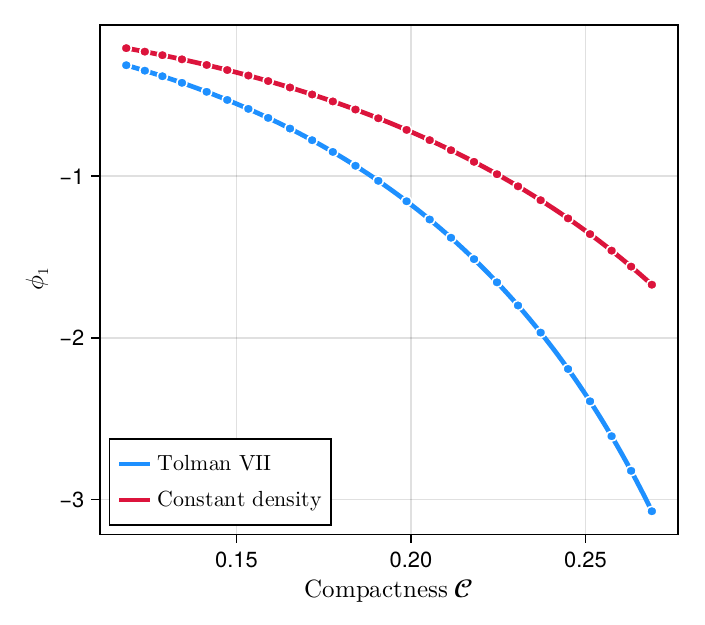}
    \caption{Core coefficient $\rc_1$ for the relevant conformalon with Boulware-like behavior at infinity as a function of compactness. The marked data points represent the same compactness-radius points for the Tolman VII solution shown in Figure~\ref{fig:tolman_vii_compactness_radius}, at which the equations of motion have been solved numerically to verify relation \eqref{eq:varphi_1_q_relation}, whose prediction is plotted as the solid line.}
    \label{fig:one-values}
\end{figure}

However, due to equation \eqref{eq:varphi_1_q_relation}, imposing $\gc_q = 0$ leads to a diverging stress-energy tensor at the core. 
We now aim to estimate the degree of divergence of the AISET at the very core when imposing this Boulware-like behavior at infinity. 
For this, we must impose $\gc_{-1} = \gc_0 = \gc_q = \gc_\infty=0$ (for one or both fields), leading to a rapid fall-off of the AISET at infinity. 
The quantity $\gc_1$ at the core can be estimated via the relation \eqref{eq:varphi_1_q_relation} and is plotted as a function of compactness in Figure~\ref{fig:one-values}. 
While the anomaly-induced energy density is integrable for $\rc_1 \neq 0$, one faces a divergent pressure anisotropy at the core. 
We can estimate the radial distance at which the anomaly-induced radial pressure $p^{(A)}_r$ becomes comparable to the classical pressure $p^\mathrm{cl.}_r$, 
\begin{align*}
    p^\mathrm{cl.}_r :=  \clasTxx{1}{1} 
    &= p_c + \mathcal{O}(r^2) 
    =  \frac{\pnodim_c}{\kappa \rl^2} 
    + \mathcal{O}(r^2) \,,
    \\
    p^{(A)}_r := \AISETxx{1}{1} 
    &= \frac{1}{r^3}\frac{8|\bgb|\rc_1}{3\rl} + \mathcal{O}(r^{-2}) \,.
\end{align*}
Using relation \eqref{eq:varphi_1_q_relation}, we know that $|\rc_1| \sim 1$ for a system with the compactness of a neutron star, which is further corroborated by the values in Figure~\ref{fig:one-values}.
The dimensionless central pressure is also an $\mathcal{O}(1)$ quantity. 
With this, we can conclude that, generally,
\begin{equation*}
    \left\vert\frac{p^\mathrm{(A)}}{p^\mathrm{cl.}}\right\vert \underset{r\to 0}{\approx} 
    \frac{8|\bgb \rc_1|}{3\rl r^3}\frac{\kappa\rl^2}{\pnodim_c} = 
    \frac{\rl\lplanck^2}{r^3}\frac{64 \pi |\bgb| |\rc_1|}{3 \,\hbar c\, \pnodim_c} \approx  0.002\frac{\rl\lplanck^2}{r^3}
    \,,
\end{equation*}
where we used $\kappa = 8\pi \lplanck^2 (\hbar c)^{-1}$, with the Planck length $\lplanck = \sqrt{\hbar G c^{-3}}$.
For a typical neutron-star-like object of size $\rl \sim 10\,\mathrm{km}$, the scale at which backreaction becomes relevant is given by 
\begin{equation} \label{eq:core_cutoff_scale}
    r \lessapprox \sqrt[3]{\lplanck^2 \rl} \approx  10^{-22}\,\mathrm{m}\,.
\end{equation}
Thus, potential backreaction effects kick in only at scales much smaller than the size of a proton, which are, however, orders of magnitude larger than the Planck scale. 

\begin{figure}[t]
    \centering
    \includegraphics[width=\linewidth]{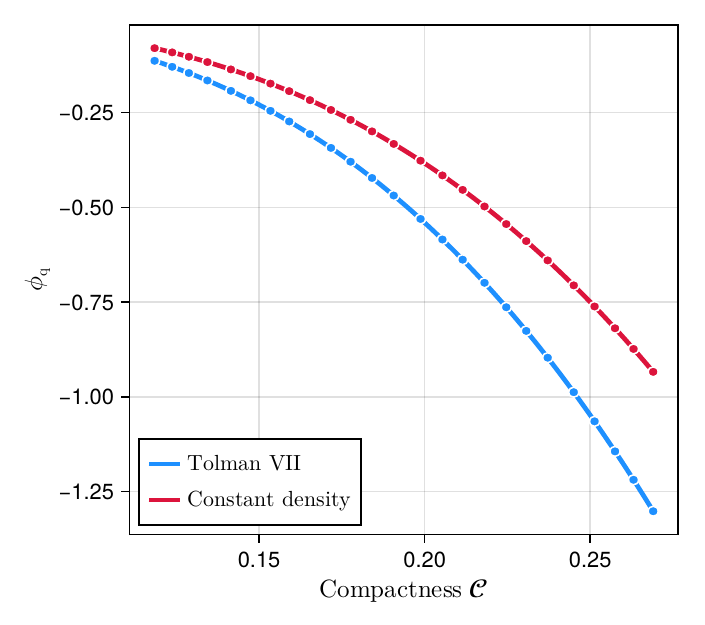}
    \caption{Asymptotic coefficient $\rc_q$ for the relevant conformalon as a function of compactness. The marked data points represent the same compactness-radius points for the Tolman VII solution shown in Figure~\ref{fig:tolman_vii_compactness_radius}, at which the equations of motion have been solved numerically to verify relation \eqref{eq:varphi_1_q_relation}, whose prediction is plotted as the solid line.}
    \label{fig:q-values}
\end{figure}

Using the constant-density star, we next demonstrate that this scale estimate remains intact even if we approach the Newtonian regime. 
Assume we keep the radius of the constant-density star fixed and decrease the mass to approach the weak-field regime. 
In this case, the central pressure for the constant-density star
\begin{equation}
    \label{eq:pnodim_central_constant_density}
    \pnodim_c^{(\mu=0)} = \lim_{\mu\to0}\pnodim(0) 
    = 6\ctvii\,\frac{1-\sqrt{1-2\ctvii}}{3\sqrt{1-2\ctvii}-1}
\end{equation}
scales as $\pnodim_c^{(\mu=0)}  \propto \ctvii^2$ in the limit of low compactness.
As is evident from \eqref{eq:f_constant_density}, we have $f_0 \sim 1 + \mathcal{O}(\ctvii)$ for $\ctvii \to 0$ and $|\rc_1| \propto f_0^{-1/2} \ctvii^2$ by virtue of \eqref{eq:varphi_1_q_relation}. 
In the limit $M \to 0$, we have $\ctvii \to 0$.
However, the scalings in compactness of $|\rc_1|$ and the central pressure cancel. 
Thus, \eqref{eq:core_cutoff_scale} remains valid, and the central divergence does not qualitatively disappear in the weak-field limit. 
This behavior is an interplay of two competing effects. 
On the one hand, the anomaly-induced stress decreases as relativistic effects become less relevant, eventually disappearing in the limit.
On the other hand, at any step, the stress-energy tensor is divergent at the core, and the scale at which the physics of the irregularity becomes relevant depends on the comparison with the classical pressure, which decreases in the same way as we approach the Newtonian regime.
This behavior opposes the expectation that the semi-classical vacuum polarization effects should become negligible as we approach the weak gravity regime.  
Far into the low-curvature regime, the predictions of the anomaly-induced effective action approximation may be compared to predictions of the Barvinsky-Vilkovisky \cite{Barvinsky:1990up} non-local expansion of the quantum effective action. 
Up to some neglected local terms, such a weak-field calculation was performed for a background spacetime with \cite{Satz:2004hf} and without \cite{Boasso:2025ofd} stellar boundaries. 
No such divergence at the core was found for a state with Boulware-like behavior at infinity.

Furthermore, the fall-off of the AISET is $\mathcal{O}(1/\rho^6)$ in the Boulware-like state, which, however, differs from the $\mathcal{O}(1/\rho^5)$ fall-off observed in \cite{Boasso:2025ofd}.
The expected fall-off behavior of the Boulware state in semi-classical gravity is $\mathcal{O}(1/\rho^5)$ \cite{Carlson:2010yw}, with the leading contribution provided by a traceless matrix contribution.
It may be possible that an invariant term can be added to the theory to reproduce this fall-off.
However, no choice of field configuration and free coefficients in this work can produce such a fall-off, which was also realized in a recent work \cite{Fecchio:2026kra}.
While we did not identify the appropriate addition, we explicitly demonstrate how the additions to the Weyl-invariant sector of the AIEA approximation affect the conclusions that can be drawn.  

Finally, we want to remark that a non-zero value $\gc_1$ requires an extremely localized charge, which would enter as a (point-like) source term in the equations of motion \eqref{eq:eom_relevant_conformalon} and \eqref{eq:eom_marginal_conformalon}, see Appendix~\ref{app:alternative_weak_formulation}. 
Thus, any state which has $\gc_1 \neq 0$ is, strictly speaking, not compatible with pure vacuum polarization effects. 

\subsection{Solutions regular at the core}

We solve for solutions with a regular stress-energy tensor at the core. 
For this, we first impose $\gc_{-1} = \gc_0 = \gc_1 = \gc_\infty=0$, resulting in a solution regular at the core and the least divergent AISET at infinity compatible with a regular core. 
The singular behavior at infinity is given in \eqref{eq:aiset_at_infty} and controlled by the non-zero value of $\gc_q$.
We show the explicit values of $\rc_q < 0$ for the relevant conformalon as a function of compactness for the Tolman VII and the constant-density star in Figure~\ref{fig:q-values}.  

From the asymptotic behavior of the energy density, we see that the gravitational mass inside a sphere of radius $\rho \gg 1$ now decreases linearly with the radial distance $r = \rl\rho$,
\begin{equation*}
    m_\mathcal{A}(\rho) =  
    M_\mathrm{cl.} - 
    M_\mathcal{A}\,\rho  + \mathcal{O}(\hbar c) \,,
\end{equation*}
with (assuming $\bw = 0$)
\begin{equation*}
    M_\mathcal{A} 
    = \frac{2\pi|\bgb|\gc_q^2}{c^2 \rl \rho_s^2}\;.
\end{equation*}
Comparing the mass $M_\mathrm{cl.}$ of the classical background with the anomaly-induced mass contribution $\rho M_\mathcal{A}$, we can estimate at which radial distance $r$ backreaction effects will become significant:
\begin{align}
    r \gtrapprox &\frac{\rl M_\mathrm{cl.}}{M_\mathcal{A}} 
    = \frac{8\pi \ctvii \rl}{c^2 \kappa} \frac{c^2 \rho_s^2 \rl^2}{2\pi |\bgb| \gc_q^2} 
    = \frac{\rl^3}{\lplanck^2} \frac{2\ctvii^3 \hbar c}{\pi |\bgb| \gc_q^2} 
    \\ \nonumber 
    &\approx 415\frac{\rl^3}{\lplanck^2} 
    \approx 2\times 10^{84}\,\mathrm{m} \approx 2\times10^{68}\,\text{light-years}\,.
\end{align}
Here, we used the fact that \eqref{eq:varphi_1_q_relation} implies that $\gc_q\sim \ctvii^3$, as well as $\bgb\sim\hbar c$.
Due to the behavior of the anomaly-induced negative mass contribution, backreaction effects are potentially interesting in this scenario. 
However, such effects only become relevant at distances much larger than the size of the observable universe.  

\begin{figure*}[p]
    \centering
    \subfloat[Energy density\label{fig:aiset_regular_at_core_energy_density}]{%
        \includegraphics[width=0.48\textwidth]{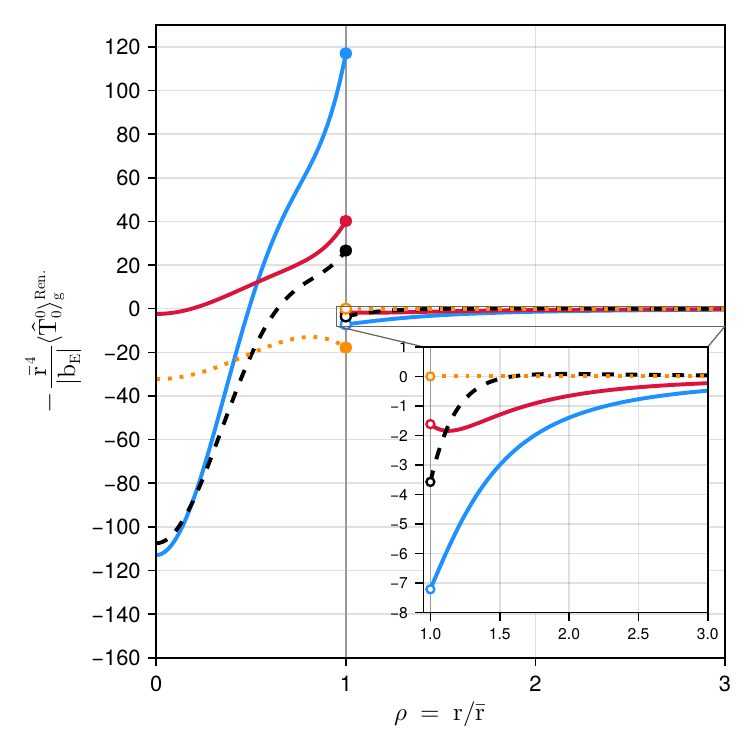}}
    \hfill
    \subfloat[Trace\label{fig:aiset_regular_at_core_trace}]{%
        \includegraphics[width=0.48\textwidth]{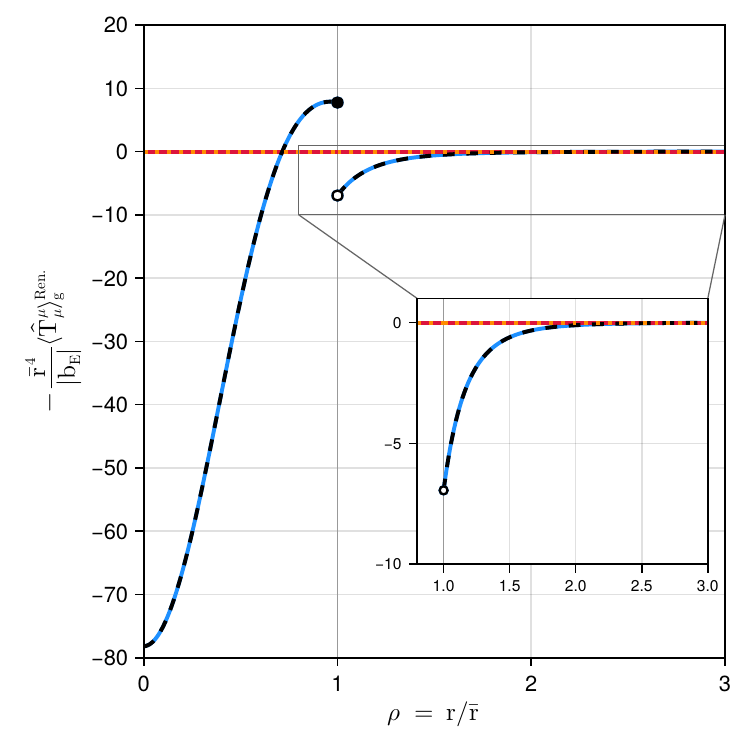}}
    \\
    \subfloat[Radial pressure\label{fig:aiset_regular_at_core_radial_pressure}]{%
        \includegraphics[width=0.48\textwidth]{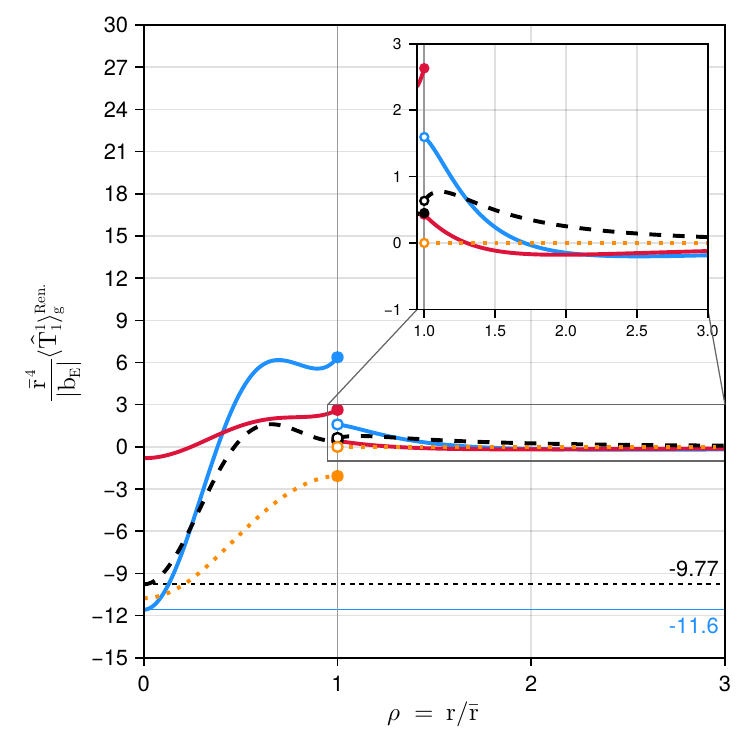}}
    \hfill
    \subfloat[Tangential pressure\label{fig:aiset_regular_at_core_tangential_pressure}]{%
        \includegraphics[width=0.48\textwidth]{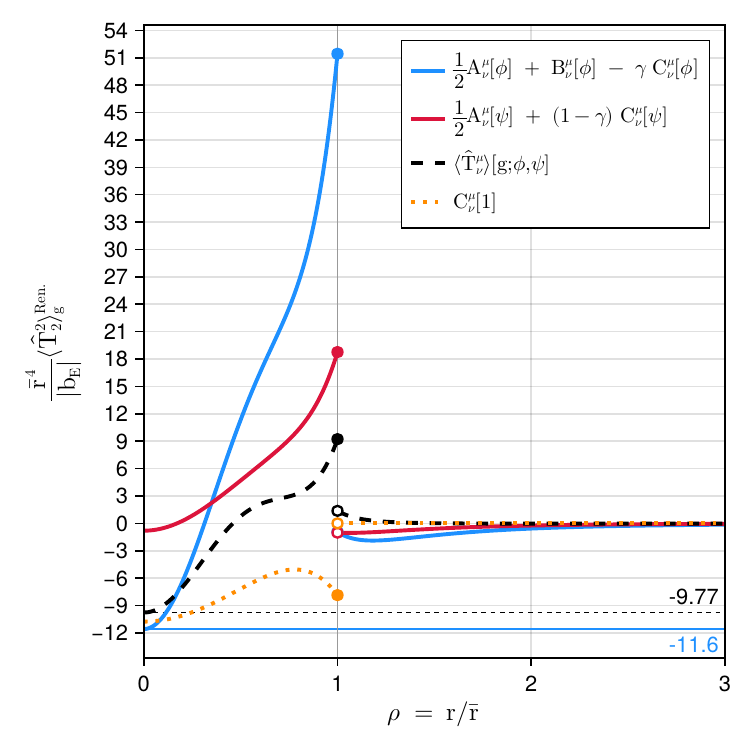}}
    \caption{AISET of the solution regular at the core, $\gc_{-1} = \gc_0 = \gc_1 = \gc_\infty = 0$, on the Tolman VII background ($\mu = 1$) at $\ctvii = 0.269$, just below the causality threshold of Figure~\ref{fig:tolman_vii_compactness_radius}, for a conformally coupled scalar field ($\aqft = 3$) and $\bw = -\bgb\aqft^2$, i.e., $\bwh = -\aqft^2/(1-\aqft)^2$.
    Shown are (a) the energy density, (b) the negative trace, (c) the radial pressure, and (d) the tangential pressure, each in units of $|\bgb|/\rl^4$, as functions of $\rho = r/\rl$.
    In each panel, the curves show, in the normalization of that panel, the single-field contribution $\frac{1}{2}\TA^\mu_\nu[\rc] + \TB^\mu_\nu[\rc] - \aqft\TC^\mu_\nu[\rc]$ of the relevant conformalon (blue), the combination $\frac{1}{2}\TA^\mu_\nu[\mc] + (1-\aqft)\TC^\mu_\nu[\mc]$ of the marginal conformalon (red), the full two-field AISET for $\bwh = -\aqft^2/(1-\aqft)^2$ (black, dashed), and $\TC^\mu_\nu[1]$ of a constant field (orange, dotted); the legend in (d) applies to all panels.
    The vertical gray line marks the stellar surface $\rho = 1$. At discontinuities across the surface, filled and open circles mark the limits from the interior and the exterior, respectively. 
    The pressure values at the core for the single- and two-field case are marked explicitly as horizontal, color-coded lines, with their numerical values annotated at the right end.
    The insets zoom into the regions marked by the gray boxes.}
    \label{fig:aiset_regular_at_core}
\end{figure*}

When the second field is taken into account, i.e., $\bw \neq 0$, additional options enter the picture.  
If both fields have the same boundary conditions, the corresponding coefficient for the marginal conformalon is given by 
\begin{equation} \label{eq:q_coeff_marginal_from_relevant}
    \mc_q = \frac{\aqft-1}{\aqft} \rc_q \;,
\end{equation}
as can be seen from \eqref{eq:varphi_1_q_relation}.
Furthermore, we see that when we choose $\bw = -\aqft^2\bgb > 0$, i.e., $\bwh = -\aqft^2/(\aqft-1)^2$, the leading contribution of the anomaly-induced energy density in \eqref{eq:aiset_at_infty} cancels, leading to an energy density which falls off sufficiently fast at infinity to avoid backreaction at infinity. 
The derivation in \cite{Numajiri:2024qgh} shows that the resulting asymptotic behavior of the AISET is a direct consequence of an additional global symmetry, introduced into the low-energy EFT by this additional Weyl-invariant contribution. 
In Figure~\ref{fig:aiset_regular_at_core}, we display the stress-energy profile of the solution regular at the core, for one and two fields, with the boundary conditions chosen as above. 
The vanishing of the anisotropy at the core is also demonstrated explicitly in Figure~\ref{fig:aiset_regular_at_core}.

We further explicitly display the contribution of $\gc_0\neq 0$, demonstrating the effects of that parameter on the solution inside the Tolman VII star, as the parameter remains entirely unconstrained by the regularity conditions imposed at infinity and at the core. 

For the chosen boundary conditions, neither of the two fields falls off to a constant value at infinity, but for a particular choice of Weyl-invariant terms, a configuration with an overall regular stress-energy tensor exists. 

Finally, we allow different boundary conditions to find a solution whose stress-energy tensor is not regular but integrable at the core. 
For this, we need to impose $\rc_{-1} = \rc_0 = \rc_1 = \rc_\infty = 0$ for the relevant conformalon, while we only fix $\mc_{-1} = \mc_{0} = \mc_{\infty} = 0$ for the second field. 
The last condition for the marginal conformalon is to choose $\rc_q^2 = |\bwh| \mc_q^2$. 
For $\bwh<0$, the leading divergent contribution at infinity then cancels in \eqref{eq:aiset_at_infty}, and backreaction effects at infinity are avoided, as the stress-energy tensor at infinity falls off sufficiently fast. 
As the relevant and marginal conformalons enter the stress-energy tensor at the core differently, see \eqref{eq:aiset_at_core}, the choice of $\rc_1 = 0$ removes the leading divergence, rendering the energy density at the core integrable. 
However, such a solution further requires a non-zero value $\mc_1 \neq 0$, which is not compatible with pure vacuum polarization effects. 

\section{Summary \& Conclusion}
  \label{sec:discussion} 
  We have developed a weak formulation of the higher-derivative conformalon equations, and applied the Riegert-Mottola-Mazur-Vaulin anomaly-induced effective action to compact star spacetimes with a stellar boundary.
Explicit applications to background spacetimes included the Tolman VII solution of Einstein's equations and Schwarzschild's constant-density star.  
One of the main strengths of the AISET approach is the fact that a multitude of possible states can be treated easily on arbitrary backgrounds, without the need for a case-by-case analysis \cite{Mottola:2023jlo}. 
We presented several solutions of the equations, representing different states, and explicitly demonstrated the impact of the Weyl-invariant sector of the AISET approximation on the existence of globally regular solutions. 
In particular, we showed that for the single-field case, there exists no globally regular solution.
One has to either deal with a diverging energy density and pressure anisotropy at the core or with a field infinitely growing in magnitude at infinity, leading to an infinite negative contribution to the Misner-Sharp mass of the spacetime at infinity. 
In the single-field case, potential backreaction effects at the core may become relevant only at microscopic scales of $10^{-22}\,\mathrm{m}$, a length scale at which the perfect-fluid description of the classical background becomes unreliable.
Furthermore, the non-vanishing value $\rc_1 \neq 0$ can be related to a distributional charge concentration at the core, which marks this state as a non-vacuum state, see also Appendix~\ref{app:alternative_weak_formulation}. 
The other state has a regular core and is compatible with a spacetime free of sources for the conformalon other than vacuum polarization effects.
For this state, backreaction effects at infinity become relevant only at scales much larger than the observable universe.
Thus, in both cases, no observable effects are expected. 
By adding Weyl-invariant terms, it is possible to obtain solutions with a globally regular stress-energy tensor.  
However, as in previous works \cite{Numajiri:2024qgh, Fecchio:2026kra}, we were still unable to identify a state that resembles the typically assumed Boulware state for a quantum field around a horizonless compact object. 
While the best candidate for the Boulware state would be the one that falls off to a constant field the fastest at infinity, that state exhibits a divergent pressure anisotropy at the core.
Using relation \eqref{eq:varphi_1_q_relation}, obtained from the integrated current non-conservation law, we showed that this divergent pressure anisotropy remains even in the Newtonian limit, despite the expectation that relativistic effects should become negligible. 
This differs from what was observed in other investigations of the effective action in the Boulware vacuum around a horizonless compact star, based on the Barvinsky-Vilkovisky low-curvature expansion \cite{Barvinsky:1990up, Satz:2004hf, Boasso:2025ofd}.   

Overall, it seems that for horizonless compact object spacetimes, the uncertainty in the Weyl-invariant sector obscures conclusions about the correct behavior of the renormalized stress-energy tensor at infinity or at the core within the framework of anomaly-induced effective actions. 
Similar observations were made when trying to model Hawking radiation within the AIEA approach \cite{Lowe:2025bxl}. 
The value of $\gc_0$ also remains completely undetermined by the boundary conditions.
Neither the fall-off at infinity nor regularity at the core constrains it, as it also corresponds to adjusting the coefficient of a Weyl-invariant term. 
However, as was explicitly demonstrated in Figure~\ref{fig:aiset_regular_at_core}, a non-zero value provides a non-vanishing contribution to the stress-energy tensor inside the star.
Overall, it seems that, in order to make this approach predictive for horizonless spacetimes, one needs either a method to fix the Weyl-invariant terms or an argument that the anomaly-determined terms dominate, as is argued near the horizon of a black hole in the Boulware state, for which this theory is believed to make reliable predictions \cite{Mottola:2006ew, Mottola:2023jlo}.

It is worth mentioning that we completely neglected any non-gravitational contributions to the trace anomaly in this work, which could, in principle, also couple to the conformalon via additional source terms in the stellar interior.
The QCD trace anomaly, for example, was proposed as a source in the conformalon equations in \cite{Mottola:2016mpl}. 
Such terms change the derivation of \eqref{eq:varphi_1_q_relation}.  
It would further be interesting to ask whether such contributions can provide a suitable source for states with $\gc_1 \neq 0$.

\begin{acknowledgments}
I want to thank Emil Mottola and Mark Paris for helpful discussions and feedback, and for encouraging me to write this paper.
I want to thank my PhD supervisor Walter Del Pozzo for allowing me to explore aspects of the AIEA approach. 
My PhD fellowship is funded by the Italian Ministry of University and Research through the project ``Nano-MetaMaterials and Devices: New Frontier Concepts for Particle and Radiation Detection'' (Grant ``Dipartimento di Eccellenza'' 2023-2027, CUP I57G22000720004) at the Department of Physics of the University of Pisa. I acknowledge support from the European Union's Horizon ERC Synergy Grant ``Making Sense of the Unexpected in the Gravitational-Wave Sky'' (Grant No. GWSky-101167314).
During the late stages of preparing this manuscript, I benefited from the use of the AI tools ChatGPT (OpenAI, GPT 6.2 Astra) and Claude (Anthropic, Opus 5.5) to review the written material, to write the plotting scripts for the figures, and to translate the numerical code base of this project from its original Mathematica version into the open-source language Julia and refine it. I take full responsibility for the content, results, and statements of this paper.
\end{acknowledgments}

\section*{Code availability}
The code used to obtain the results of this work is publicly available at \url{https://github.com/Joachim-Pomper/AIEA_on_compact_star_spacetimes}.

\appendix
\section{Frobenius analysis at the core}
  \label{app:frobenius_analysis}
  The expressions for the coefficient functions $Q_{4-k}$ in \eqref{eq:eom_spherical_symmetry} are given by
\begin{align}
    Q_1 &= 4 + \frac{\rho}{f h}\left( f^\prime h + 3 h^\prime f\right) \\
    Q_2 &= \frac{4}{3}\frac{h-1}{h} 
    + \rho \left(
        \frac{10f^\prime}{3f} + \frac{22h^\prime}{3h}
    \right) \\ \nonumber
    &+ \rho^2 \left(
        \frac{2f^{\prime\prime}}{3f} +\frac{11 f^\prime h^\prime}{6fh} - \frac{7f^{\prime 2}}{12 f^2} +\frac{3 h^{\prime 2}}{4h^2} + \frac{2h^{\prime\prime}}{h}
    \right) \\
    Q_3 &=
    \rho\left(
        \frac{f^\prime}{f} + \frac{h^\prime}{3h} - \frac{2f^\prime}{3fh} - \frac{2h^\prime}{3h^2}
    \right)\\\nonumber
    & +\rho^2\left(
        \frac{5f^{\prime\prime}}{3f}-\frac{4f^{\prime 2}}{3f^2} + \frac{10 f^\prime h^\prime}{3fh} + \frac{2h^{\prime 2}}{3h^2} +\frac{7h^{\prime\prime}}{3h}
    \right)\\\nonumber
    & + \rho^3\left(
        \frac{f^{\prime 3}}{2f^3} - \frac{3f^{\prime}f^{\prime\prime}}{4f^2} + \frac{f^{\prime\prime\prime}}{6f}
        - \frac{2f^{\prime 2} h^\prime}{3 f^2 h} + \frac{7 f^{\prime\prime}h^\prime}{12 f h} 
    \right. \\ \nonumber
    &\left. \quad\quad\quad\quad\quad
        + \frac{7 f^{\prime}h^{\prime\prime}}{12 f h} 
        + \frac{f^\prime h^{\prime 2}}{6fh^2}
        + \frac{h^\prime h^{\prime\prime}}{4h^2} 
        + \frac{hh^{\prime\prime\prime}}{2h^2}
    \right)\,.
\end{align}
Next, we define the auxiliary function $I[\beta](\rho)$ and its Taylor expansion coefficients $I_n(\beta)$: 
\begin{align} \nonumber
    \frac{I[\beta](\rho)}{\beta} &= (\beta-1)(\beta-2)(\beta-3) + (\beta-1)(\beta-2)Q_1(\rho)\; \\
    &+ (\beta-1)Q_2(\rho) + Q_3(\rho) = \sum_{n=0}^\infty \frac{I_n (\beta)}{\beta} \rho^n\,.
\end{align}
The solutions $\bar{\beta}$ of the indicial equation $I_0(\bar{\beta}) = I[\bar{\beta}](0) = 0$ provide us with information about the power series ansatz solving the homogeneous part of the equation \cite{ince2012ordinary}.
With $\lim_{\rho\to 0}Q_1 = 4$ and $\lim_{\rho\to 0}Q_2 = \lim_{\rho\to 0}Q_3 = 0$, we can see that there are four zeros $\bar{\beta} = -1,0,1,2$, indicating that the ansatz \eqref{eq:generic_ansatz_core} is well suited.
However, at this point, we cannot exclude logarithmic terms in the generic ansatz.
We demonstrate their absence below by substituting the power series ansatz \eqref{eq:generic_ansatz_core} into equation \eqref{eq:eom_spherical_symmetry}, together with generic Taylor expansions of the metric functions $f(\rho)$ and $h(\rho)$.
This provides a power series of the source term $S = \sum_{k=-1}^\infty s_{k}\,\rho^k$.
If we multiply \eqref{eq:eom_spherical_symmetry} by a factor of $\rho^4$ and compare the terms in the series expansion order by order, we obtain a linear system of equations \cite{ince2012ordinary}:
\begin{equation}
    \forall k = -1,0,1,2,\dots\;:\;\sum_{n = -1}^k I_{k-n}(n)\gc_{n} = s_k \;.
\end{equation}
If we restrict the power series of the metric functions as required by the regularity assumptions \eqref{eq:regularity_condition_f}-\eqref{eq:regularity_condition_h}, all equations for $k<3$ are satisfied by the generic ansatz \eqref{eq:generic_ansatz_core}, due to the vanishing of all $I$-coefficients.
The solutions to the remaining equations for $k\geq3$ are determined via a recursion relation that depends on the choice of the first four coefficients $\gc_{-1}$, $\gc_{0}$, $\gc_{1}$ and $\gc_{2}$.
Note that if we only assume $h_0=1$ and $f_1=h_1=0$, then $I_3(-1) = \frac{2h_3}{3} - \frac{2f_3}{f_0} \neq 0$ forces $\gc_{-1}=0$. 
This is different from the condition that renders $\Box R$ finite. 
The other coefficients remain zero.
However, this imposes the restriction $\gc_{-1}=0$, and the ansatz only provides a particular solution.
Further relaxing the assumption on $h_0$ causes most terms on both sides of the equation to become non-zero. 
These findings formalize the remark on the interplay between the regularity of the spacetime background and the conformalon solution, which was already explicitly demonstrated for the Hayward spacetime in \cite{Numajiri:2024qgh}.

\section{Surface layer contributions at stellar surface}
  \label{app:matching_condition_proof}
  We now want to investigate the stress-energy tensor of the conformalon at the stellar boundary, utilizing tensor distribution theory \cite{Steinbauer:2006qi, Steinbauer:2008gn, Reina_2016}.  
If the conformalon field is defined as a regular distribution, whose kernel satisfies the matching conditions \eqref{eq:conformal_matching_conditions_1} and \eqref{eq:conformal_matching_conditions_2}, it follows that the tensors $\TA_{\mu\nu}$, $\TB_{\mu\nu}$, and $\TC_{\mu\nu}$, whose full expressions are given in \cite{Mottola:2006ew}, are well defined in a distributional sense. 
Furthermore, the following partial conservation laws
\begin{align}
    \nabla_\mu \TA^\mu_{\nu}[g,\gc,\gc] &= -2\left(\pan\gc \nabla_\nu\gc\right) \;,\\
    \nabla_\mu \TB^\mu_{\nu}[g,\gc] &= \frac{1}{2}\left(\GB-\frac{2}{3}\Box R\right)\nabla_\nu \gc \;,\\
    \nabla_\mu \TC^\mu_{\nu}[g,\gc] &= \frac{\CC}{2}\nabla_\nu \gc  \;,
\end{align}
hold in the same distributional sense, despite the appearance of several products of derivatives of the metric and the conformalon field, due to the regularity conditions of the conformalon field.
On-shell, this leads to an overall distributional conservation law of the AISET:
\begin{equation}
    \nabla_\mu\AISETxx{\mu}{\nu} = 0\,.
\end{equation} 

However, this does not prevent the appearance of singular tensor distributions in the AISET, which need to be investigated separately.   
This becomes clear by taking the trace of the stress-energy tensor. In particular,
\begin{align}
    \TA^\mu_{\mu}[g,\varphi,\varphi] &= 0 = \TC^\mu_{\mu}[g,\varphi] \,,\\
    \TB^\mu_{\mu}[g,\varphi] &= 2 \pan \gc \,.
\end{align}
As the background metric satisfies the second Darmois-Israel-Lanczos condition across the boundary, a potential singular contribution must arise from the conformalon field.  
If the matching conditions \eqref{eq:conformal_matching_conditions_1} and \eqref{eq:conformal_matching_conditions_2} are satisfied, singular contributions in $2 \pan \gc$ can appear due to the irregularity of $R$.
As a singular distribution cannot arise by adding regular distributions, one must conclude that there can be singular distributions in each component of the stress-energy tensor itself, leading to a distributional surface-layer contribution from the conformalon field. 
Let us stress that the classical stress-energy tensor sourcing the background does not feature such a surface-layer contribution, and one might thus worry about the backreaction of the conformalon field on the background at the boundary.
In the following, we show that the surface layer sourced by the conformalon only affects short-range physics, irrelevant to the macroscopic physics of the Tolman VII star, and can thus be omitted.  
For simplicity, we restrict ourselves to the case with $\discon{\enodim} = 0$, simplifying \eqref{eq:conformalon_d2_matching} and \eqref{eq:conformalon_d3_matching}. 
This corresponds to the Tolman VII solution presented in Section~\ref{sec:tolman_solution}. 
In this case, the singular contribution manifests as a $\delta_\Sigma$-distribution. 
Note that this is not generic, and more complicated singular structures could arise; see, for example, \cite{Reina_2016}. 
We further specialize to the single-field case $\gc = \rc$, i.e., $\bw = 0$.
The functions $X = f,h,\gc$, as well as the stress-energy tensor, take the following distributional form: 
\begin{align*}
    X &= \,{^+X} \Theta(\lambda) + {^-X}\Theta(-\lambda) \;,\\%
    T^\mu_\nu(x) &= {^+T^\mu_\nu}\Theta(\lambda) + {^-T^\mu_\nu}\Theta(-\lambda) + \sing{T^\mu_\nu}\delta_\Sigma(\lambda)\,.
\end{align*}
The definition of the $\delta_\Sigma$-distribution follows \cite{Reina_2016}.
We estimate the singular contribution $\sing{T^\mu_\nu}$ by a straightforward calculation of the stress-energy tensor from the distribution-valued fields $X$, using the explicit expressions provided in \cite{Mottola:2006ew} for the AISET:
\begin{align} 
    \frac{3\rl^4}{\bgb}\sing{\AISETxx{0}{0}} =
    &\; h \discon{h^{\prime\prime}}\rc^\prime
    + 2 h^2 \discon{\rc^{\prime\prime\prime}} \\ 
    \nonumber
    &- 2 \aqft h^2 \rc \discon{\dlogf^{\prime\prime}} 
    - \aqft h \rc\left(\dlogf - \frac{2}{\rho} \right) \discon{h^{\prime\prime}}\\
    =&2\left(\cbr\hb-2\aqft\hb\rcb\right)\,\discon{\enodim^\prime} 
    \label{eq:singular_distribution_energy_density_aiset} \\
    \frac{3\rl^4}{\bgb}\sing{\AISETxx{1}{1}} =&\; 0 \\
    \frac{3\rl^4}{\bgb}\sing{\AISETxx{2}{2}} =
    & \;h \discon{h^{\prime\prime}}\rc^\prime
    + 2 h^2 \discon{\rc^{\prime\prime\prime}} \\ \nonumber
    &+ \aqft h^2 \rc \discon{\dlogf^{\prime\prime}} 
    + \frac{\aqft h \rc}{2}\left(\dlogf - \frac{2}{\rho} \right) \discon{h^{\prime\prime}}\\
    =&2\left(\cbr\hb+\aqft\hb\rcb\right)\discon{\enodim^\prime}\,.
\end{align}

Let us assume a classical energy density $T^0_0 = -e_0(1-\rho) + \mathcal{O}((1-\rho)^2)$. 
The surface-layer discontinuity in this case is given by $\discon{\enodim^\prime} = \kappa\rl^2e_0$. 
In order to estimate the relevance of this contribution at the boundary, we compare the classical energy density integrated over a radial shell of thickness $2\varepsilon \ll 1$ with the integrated singular contribution of the AISET: 
\begin{equation}\label{eq:backreaction_estimate_boundary}
    \left\vert\frac{
        \sing{\AISETxx{0}{0}}
        }{
        \int_{1-\varepsilon}^{1+\varepsilon}  \clasTxx{0}{0} \rho^2 \sqrt{\frac{f}{h}} \d \rho
        } \right\vert
        \approx \frac{\bgb\discon{\enodim^\prime}}{\rl^4 e_0 (\varepsilon^2 + \mathcal{O}(\varepsilon^3))} 
        \approx\, \frac{\lplanck^2}{\rl^2 \varepsilon^2}\,. 
\end{equation}
Here, we assumed the dimensionless coefficient in \eqref{eq:singular_distribution_energy_density_aiset}, multiplying $\discon{\enodim^\prime}$, to be of order unity and $\varepsilon$ to be very small, dropping subdominant contributions. 
We further used $\bgb \approx \hbar c$. 
If the two contributions are required to be approximately equal, we obtain $\rl \varepsilon \approx \lplanck$. 
Thus, corrections become relevant only on length scales comparable to the Planck length or smaller, and can effectively be neglected.
Finally, let us remark that the stress-energy contributions of the local counterterm \eqref{eq:local_counterterm}, used to absorb the physics of the $\Box R$ term, will also add contributions to the boundary layer \cite{Reina_2016}, which have been neglected here.

\section{Alternative weak formulation}
  \label{app:alternative_weak_formulation}
  In the weak formulation \eqref{eq:weak_sense_conformalon_equation} of the main text, the origin was excised by choosing test functions $\delta\gc$ that vanish at $\rho = 0$.
Here we drop this restriction and allow arbitrary smooth test functions that only vanish at infinity. 
We however restrict to static, spherically symmetric functions $\gc = \gc(r)$ and test functions $\delta \gc = \delta \gc(r)$. 

The center of the star traces out the timelike worldline $\Gamma_0$ at $\rho = 0$, and we define the delta distribution supported on it by
\begin{equation}
    \int_\mathcal{M} \dg{x}\, \delta_{\Gamma_0}\, \delta\gc 
    := \int_{\Gamma_0} \delta\gc\, \d\ell \,,
\end{equation}
with $\d\ell = \rl \sqrt{f_0}\,\d\tau$ the proper length along ${\Gamma_0}$, such that $\delta_{\Gamma_0}$ is the three-dimensional delta function with respect to the proper volume of the spatial slices.
We can define its d'Alembert derivative as  
\begin{equation}
    \int_\mathcal{M} \dg{x}\, \Box \delta_{\Gamma_0}\, \delta\gc 
    := \int_{\Gamma_0} \Box\delta\gc\, \d\ell \,.
\end{equation}
Applying Stokes' theorem three times on $\mathcal{M}_\pm$ with a thin tube $\Gamma_\varepsilon$ around ${\Gamma_0}$ removed, we can roll over several derivatives to obtain
\begin{align}\label{eq:weak_form_with_core}
    &0 = \int_{\mathcal{M}_+ \cup \mathcal{M}_-} \dg{x} \left(
        \pan \gc - \agb \GB - \acc \CC - \cbr \Box R
    \right)\delta \gc \nonumber\\
    &= -\int_{\mathcal{M}_+ \cup \mathcal{M}_-} \dg{x} \left( \nabla_\mu\gc\,\nabla^\mu\Box\delta\gc + \cbr R\,\Box \delta \gc \right) \nonumber\\
    &- \int_{\mathcal{M}_+ \cup \mathcal{M}_-} \dg{x}\, 2\left(R_{\mu\nu}-\frac{R}{3}g_{\mu\nu}\right)\nabla^\nu\gc \left(\nabla^\mu\delta\gc \right) \nonumber\\
    &- \int_{\mathcal{M}_+ \cup \mathcal{M}_-} \dg{x} \left(\agb \GB + \acc \CC\right)\delta\gc \\
    &+ \int_\Sigma \left( \discon{J_\mu} \delta \gc - \discon{\Box \gc - \cbr R}\nabla_\mu \delta \gc + \discon{\nabla_\mu\gc}\Box\delta\gc \right)\d \Sigma^\mu \nonumber\\
    &- \lim_{\varepsilon\to 0}\int_{\Gamma_\varepsilon} \left( J_\mu \delta \gc - \left(\Box \gc - \cbr R\right)\nabla_\mu \delta \gc + \nabla_\mu\gc\,\Box\delta\gc \right)\d S^\mu \,.\nonumber
\end{align}
This integral equation must vanish for any choice of test function. 
As we can choose functions such that individual derivatives are respectively non-vanishing on the boundary, all terms in the second line from below must vanish individually, again providing the matching conditions \eqref{eq:conformal_matching_conditions_1} and \eqref{eq:conformal_matching_conditions_2} across the stellar surface $\Sigma$. 
For the integral over the vanishing tube, let us define a charge 
\begin{align}\nonumber
    Q &:= \lim_{\varepsilon\to 0}\oint_{S_\varepsilon} J_\mu\,\d S^\mu
    = 4\pi\rl^2\lim_{\rho\to 0}\rho^2 J_r \\\label{eq:point_charge_core}
    &= -\frac{8\pi}{\rl}\left(\gc_1 + \frac{f_2 - f_0 h_2}{2f_0}\gc_{-1}\right) \,,
\end{align}
by integrating the outward flux of the current \eqref{eq:cont_current} through a small sphere $S_\varepsilon$ of dimensionless radius $\varepsilon$. 
Here we used \eqref{eq:flux_at_core}.
In a similar fashion we define
\begin{align}\nonumber
    \tilde{Q} &:= \lim_{\varepsilon\to 0}\oint_{S_\varepsilon} \nabla_\mu \gc\,\d S^\mu
    = 4\pi\rl^2\lim_{\rho\to 0}\rho^2 \nabla_r \gc \\\label{eq:field_charge_core}
    &= -4\pi\rl\,\gc_{-1} \,.
\end{align}
The last equality follows directly from \eqref{eq:generic_ansatz_core} with $\nabla_r = \rl^{-1}\partial_\rho$.
To evaluate the tube integral in \eqref{eq:weak_form_with_core}, we note that the tube $\Gamma_\varepsilon$ is foliated by the spheres $S_\varepsilon$, such that $\int_{\Gamma_\varepsilon} \d S^\mu = \int_{\Gamma_0}\d\ell\oint_{S_\varepsilon}\d S^\mu$ in the limit $\varepsilon\to 0$, with $\d S^\mu$ pointing away from ${\Gamma_0}$.
We first show that the middle term vanishes.
For the metric \eqref{eq:metric_genearl_form}, the d'Alembertian of a static, spherically symmetric function reads
\begin{equation}
    \Box\gc = \frac{1}{\rl^2\rho^2\sqrt{f h}}\,\partial_\rho\left(\rho^2\sqrt{\frac{f}{h}}\,\partial_\rho\gc\right) \,.
\end{equation}
Inserting \eqref{eq:generic_ansatz_core} together with \eqref{eq:regularity_condition_f} and \eqref{eq:regularity_condition_h}, we find that
\begin{equation}
    \Box\gc - \cbr R = \frac{2}{\rl^2\rho}\left(\gc_1 - \frac{f_2 + f_0 h_2}{2f_0}\gc_{-1}\right) + \mathcal{O}(1) \,,
\end{equation}
where we used that the Ricci scalar $R$ is finite at the core.
Since the test function is smooth, its gradient is bounded.
With the area $4\pi\rl^2\varepsilon^2$ of $S_\varepsilon$, the middle term thus scales as
\begin{align*}
    \oint_{S_\varepsilon}&\left(\Box\gc - \cbr R\right)\nabla_\mu\delta\gc\,\d S^\mu \\
    &= 4\pi\rl^2\varepsilon^2\left(\Box\gc - \cbr R\right)\nabla_r\delta\gc= \mathcal{O}(\varepsilon^1) \xrightarrow{\varepsilon\to 0} 0 \,.
\end{align*}
In the remaining two terms, $\delta\gc$ and $\Box\delta\gc$ are continuous at ${\Gamma_0}$ and can be pulled out of the sphere integrals in the limit $\varepsilon\to 0$, while the fluxes of $J_\mu$ and $\nabla_\mu\gc$ converge to $Q$ and $\tilde Q$, respectively.
Using the definitions of $\delta_{\Gamma_0}$ and $\Box\delta_{\Gamma_0}$, the tube integral becomes
\begin{align}\nonumber
    \lim_{\varepsilon\to 0}&\int_{\Gamma_\varepsilon} \left( J_\mu \delta \gc - \left(\Box \gc - \cbr R\right)\nabla_\mu \delta \gc + \nabla_\mu\gc\,\Box\delta\gc \right)\d S^\mu \\\nonumber
    &= Q \int_{\Gamma_0} \delta\gc\, \d\ell + \tilde{Q} \int_{\Gamma_0} \Box\delta\gc\, \d\ell \\\label{eq:tube_contribution_core}
    &= \int_\mathcal{M} \dg{x} \left( Q\,\delta_{\Gamma_0} + \tilde{Q}\,\Box\delta_{\Gamma_0} \right)\delta\gc \,.
\end{align}
The bulk integrals in \eqref{eq:weak_form_with_core} are finite, as they contain at most first derivatives of $\gc$, which diverge at most as $\nabla_r\gc\sim\rho^{-2}$.
Now, as \eqref{eq:weak_form_with_core} must vanish for any test function, it follows that 
\begin{equation}
    \gc_{-1} = 0 \,,\quad \gc_1 = 0 \,,
\end{equation}
which is precisely the regularity condition at the core.
If one wants to consider non-vanishing values for $\gc_{-1}$ or $\gc_1$, one needs to supplement the equation with additional distributional sources that cancel these terms in the weak equations. 
Hence, in the distributional sense, we obtain 
\begin{equation}\label{eq:point_source_core}
    \pan\gc - \agb\GB - \acc\CC - \cbr\Box R = Q\,\delta_{\Gamma_0} + \tilde{Q}\,\Box\delta_{\Gamma_0} \,.
\end{equation}
The excised formulation of the main text is blind to the right-hand side of this distributional equation, as the test functions vanish at the core.

\section{Expression for the AISET in spherically symmetric spacetime}
  \label{app:aiset_explicit}
  We present the explicit expressions for the non-zero components of the tensors $\TA_{\mu\nu}[g, \gc,\gc]$, $\TB_{\mu\nu}[g, \gc]$ and $\TC_{\mu\nu}[g, \gc]$, used to construct the anomaly-induced stress-energy tensor \eqref{eq:decomposition_of_aiset}, when restricting to the spherically symmetric spacetime ansatz in \eqref{eq:metric_genearl_form}. 
\begin{widetext}
\setlength{\jot}{2pt}
\newcommand{\compsep}{4pt}
\begin{align*}
    \rl^4 A^{0}_{0}[g,\gc,\gc] &= 
    {\varphi^{\prime}} {\varphi^{\prime\prime}}\left(
        \frac{2 \, {f^{\prime}} {h}^{2}}{{f}} 
        + \frac{2}{3} \, {h} {h^{\prime}} 
        - \frac{8 \, {h}^{2}}{3 \, {\rho}}
    \right) 
    + {\varphi^{\prime}} {\varphi^{\prime\prime\prime}} \left(
        \frac{2}{3} \, {h}^{2}\right) 
        + {\varphi^{\prime\prime}}^{2}\left(-\frac{1}{3} \, {h}^{2}
    \right) 
    \\
    &+ {\varphi^{\prime}}^{2}\left(
        -\frac{3 \, {f^{\prime}}^{2} {h}^{2}}{4 \, {f}^{2}} 
        + \frac{{f^{\prime\prime}} {h}^{2}}{{f}} 
        + \frac{3 \, {f^{\prime}} {h} {h^{\prime}}}{2 \, {f}} 
        - \frac{1}{12} \, {h^{\prime}}^{2} 
        + \frac{1}{3} \, {h} {h^{\prime\prime}} 
        + \frac{2 \, {f^{\prime}} {h}^{2}}{{f} {\rho}} 
        - \frac{2 \, {h} {h^{\prime}}}{{\rho}} 
        - \frac{8 \, {h}^{2}}{3 \, {\rho}^{2}} 
        - \frac{4 \, {h}}{3 \, {\rho}^{2}}
    \right) \displaybreak[0]\\[\compsep]
    \rl^4 A^{1}_{1}[g,\gc,\gc] 
    &= {\varphi^{\prime}} {\varphi^{\prime\prime}}\left(
        -\frac{2 \, {f^{\prime}} {h}^{2}}{3 \, {f}} 
        - 2 \, {h} {h^{\prime}} 
        - \frac{8 \, {h}^{2}}{3 \, {\rho}}
    \right) 
    + {\varphi^{\prime}} {\varphi^{\prime\prime\prime}}\left(
        -2 \, {h}^{2}
    \right) 
    + {\varphi^{\prime\prime}}^{2}\left(
        {h}^{2}
    \right) \\
    &+ {\varphi^{\prime}}^{2}\left(
        \frac{11 \, {f^{\prime}}^{2} {h}^{2}}{12 \, {f}^{2}} 
        - \frac{{f^{\prime\prime}} {h}^{2}}{3 \, {f}} 
        - \frac{{f^{\prime}} {h} {h^{\prime}}}{2 \, {f}} 
        + \frac{1}{4} \, {h^{\prime}}^{2} 
        - {h} {h^{\prime\prime}} 
        - \frac{10 \, {f^{\prime}} {h}^{2}}{3 \, {f} {\rho}} 
        - \frac{2 \, {h} {h^{\prime}}}{{\rho}} 
        + \frac{8 \, {h}^{2}}{3 \, {\rho}^{2}} 
        + \frac{4 \, {h}}{3 \, {\rho}^{2}}
    \right) \displaybreak[0]\\[\compsep]
    \rl^4 A^2_2[g,\gc,\gc] 
    &= {\varphi^{\prime}} {\varphi^{\prime\prime}}\left(
        -\frac{2 \, {f^{\prime}} {h}^{2}}{3 \, {f}} 
        + \frac{2}{3} \, {h} {h^{\prime}} 
        + \frac{8 \, {h}^{2}}{3 \, {\rho}}
    \right) 
    + {\varphi^{\prime}} {\varphi^{\prime\prime\prime}}\left(
        \frac{2}{3} \, {h}^{2}
    \right) 
    + {\varphi^{\prime\prime}}^{2}\left(
        -\frac{1}{3} \, {h}^{2}
    \right) \\
    & + {\varphi^{\prime}}^{2}\left(
        -\frac{{f^{\prime}}^{2} {h}^{2}}{12 \, {f}^{2}} 
        - \frac{{f^{\prime\prime}} {h}^{2}}{3 \, {f}} 
        - \frac{{f^{\prime}} {h} {h^{\prime}}}{2 \, {f}} 
        - \frac{1}{12} \, {h^{\prime}}^{2} 
        + \frac{1}{3} \, {h} {h^{\prime\prime}} 
        + \frac{2 \, {f^{\prime}} {h}^{2}}{3 \, {f} {\rho}} 
        + \frac{2 \, {h} {h^{\prime}}}{{\rho}}
    \right)
    \displaybreak[0]\\[\compsep]
    \rl^4 B^{0}_{0}[g,\gc] 
    &= {\varphi^{\prime\prime\prime\prime}}\left(
        \frac{2}{3} \, {h}^{2}
    \right) 
    + {\varphi^{\prime\prime\prime}}\left(
        \frac{{f^{\prime}} {h}^{2}}{3 \, {f}} 
        + 2 \, {h} {h^{\prime}} 
        + \frac{8 \, {h}^{2}}{3 \, {\rho}}
    \right) \\
    & + {\varphi^{\prime\prime}}\left(
        -\frac{{f^{\prime}}^{2} {h}^{2}}{2 \, {f}^{2}} 
        + \frac{{f^{\prime\prime}} {h}^{2}}{3 \, {f}} 
        + \frac{2 \, {f^{\prime}} {h} {h^{\prime}}}{3 \, {f}} 
        + \frac{1}{2} \, {h^{\prime}}^{2} 
        + \frac{4}{3} \, {h} {h^{\prime\prime}} 
        + \frac{16 \, {h} {h^{\prime}}}{3 \, {\rho}} 
        + \frac{4 \, {h}^{2}}{{\rho}^{2}} 
        - \frac{4 \, {h}}{{\rho}^{2}}
    \right) \\
    &+ {\varphi^{\prime}}\Bigg(
        \frac{5 \, {f^{\prime}}^{3} {h}^{2}}{12 \, {f}^{3}} 
        - \frac{{f^{\prime}} {f^{\prime\prime}} {h}^{2}}{2 \, {f}^{2}} 
        - \frac{{f^{\prime}}^{2} {h} {h^{\prime}}}{2 \, {f}^{2}} 
        + \frac{{f^{\prime\prime}} {h} {h^{\prime}}}{6 \, {f}} 
        + \frac{{f^{\prime}} {h^{\prime}}^{2}}{12 \, {f}} 
        + \frac{{f^{\prime}} {h} {h^{\prime\prime}}}{6 \, {f}} 
        + \frac{1}{6} \, {h^{\prime}} {h^{\prime\prime}} 
        + \frac{1}{3} \, {h} {h^{\prime\prime\prime}}  
        \\ &\quad\quad\quad
        - \frac{2 \, {f^{\prime\prime}} {h}^{2}}{3 \, {f} {\rho}}
        -\frac{2 \, {f^{\prime}} {h} {h^{\prime}}}{3 \, {f} {\rho}} 
        + \frac{2 \, {h^{\prime}}^{2}}{3 \, {\rho}} 
        + \frac{4 \, {h} {h^{\prime\prime}}}{3 \, {\rho}} 
        - \frac{2 \, {f^{\prime}} {h}^{2}}{3 \, {f} {\rho}^{2}} 
        + \frac{16 \, {h} {h^{\prime}}}{3 \, {\rho}^{2}} 
        + \frac{4 \, {h}^{2}}{3 \, {\rho}^{3}} 
        - \frac{2 \, {h^{\prime}}}{{\rho}^{2}} 
        - \frac{4 \, {h}}{3 \, {\rho}^{3}}
    \Bigg) \displaybreak[0]\\[\compsep]
    \rl^4 B^{1}_{1}[g,\gc]
    &= {\varphi^{\prime\prime\prime}}\left(
        \frac{{f^{\prime}} {h}^{2}}{3 \, {f}} 
        + \frac{4 \, {h}^{2}}{3 \, {\rho}}
    \right) + {\varphi^{\prime\prime}}\left(
        \frac{{f^{\prime}}^{2} {h}^{2}}{3 \, {f}^{2}} 
        - \frac{{f^{\prime\prime}} {h}^{2}}{3 \, {f}} 
        + \frac{{f^{\prime}} {h} {h^{\prime}}}{3 \, {f}} 
        + \frac{4 \, {f^{\prime}} {h}^{2}}{3 \, {f} {\rho}} 
        + \frac{4 \, {h} {h^{\prime}}}{3 \, {\rho}} 
        + \frac{8 \, {h}^{2}}{3 \, {\rho}^{2}}
    \right) \\
    &+ {\varphi^{\prime}}\Bigg(
        \frac{{f^{\prime}}^{3} {h}^{2}}{4 \, {f}^{3}} 
        - \frac{2 \, {f^{\prime}} {f^{\prime\prime}} {h}^{2}}{3 \, {f}^{2}} 
        + \frac{{f^{\prime\prime\prime}} {h}^{2}}{3 \, {f}} 
        - \frac{{f^{\prime}}^{2} {h} {h^{\prime}}}{6 \, {f}^{2}} 
        + \frac{{f^{\prime\prime}} {h} {h^{\prime}}}{3 \, {f}} 
        - \frac{{f^{\prime}} {h^{\prime}}^{2}}{12 \, {f}} 
        + \frac{{f^{\prime}} {h} {h^{\prime\prime}}}{3 \, {f}} 
        - \frac{{f^{\prime}}^{2} {h}^{2}}{{f}^{2} {\rho}} 
        \\ &\quad\quad\quad
        + \frac{2 \, {f^{\prime\prime}} {h}^{2}}{3 \, {f} {\rho}} 
         + \frac{4 \, {f^{\prime}} {h} {h^{\prime}}}{3 \, {f} {\rho}} 
        - \frac{{h^{\prime}}^{2}}{3 \, {\rho}} 
        + \frac{4 \, {h} {h^{\prime\prime}}}{3 \, {\rho}} 
        + \frac{14 \, {f^{\prime}} {h}^{2}}{3 \, {f} {\rho}^{2}} 
        + \frac{4 \, {h} {h^{\prime}}}{3 \, {\rho}^{2}} 
        - \frac{4 \, {h}^{2}}{{\rho}^{3}} 
        - \frac{2 \, {f^{\prime}} {h}}{{f} {\rho}^{2}} 
        + \frac{4 \, {h}}{3 \, {\rho}^{3}}
    \Bigg) \displaybreak[0]\\[\compsep]
    \rl^4 B^{2}_{2}[g,\gc]
    &= {\varphi^{\prime\prime\prime\prime}}\left(
        \frac{2}{3} \, {h}^{2}
    \right) + {\varphi^{\prime\prime\prime}}\left(
        \frac{2 \, {f^{\prime}} {h}^{2}}{3 \, {f}} 
        + 2 \, {h} {h^{\prime}} + \frac{2 \, {h}^{2}}{{\rho}}
    \right) \\
    &+ {\varphi^{\prime\prime}}\left(
        -\frac{{f^{\prime}}^{2} {h}^{2}}{2 \, {f}^{2}} 
        + \frac{2 \, {f^{\prime\prime}} {h}^{2}}{3 \, {f}} 
        + \frac{4 \, {f^{\prime}} {h} {h^{\prime}}}{3 \, {f}} 
        + \frac{1}{2} \, {h^{\prime}}^{2} 
        + \frac{4}{3} \, {h} {h^{\prime\prime}} 
        + \frac{8 \, {f^{\prime}} {h}^{2}}{3 \, {f} {\rho}} 
        + \frac{4 \, {h} {h^{\prime}}}{{\rho}} 
        - \frac{2 \, {h}^{2}}{{\rho}^{2}} 
        + \frac{2 \, {h}}{3 \, {\rho}^{2}}
    \right) \displaybreak[0]\\
    & + {\varphi^{\prime}}\Bigg(
        \frac{{f^{\prime}}^{3} {h}^{2}}{6 \, {f}^{3}} 
        - \frac{{f^{\prime}} {f^{\prime\prime}} {h}^{2}}{6 \, {f}^{2}} 
        - \frac{{f^{\prime}}^{2} {h} {h^{\prime}}}{3 \, {f}^{2}} 
        + \frac{{f^{\prime\prime}} {h} {h^{\prime}}}{3 \, {f}} 
        + \frac{{f^{\prime}} {h^{\prime}}^{2}}{6 \, {f}} 
        + \frac{{f^{\prime}} {h} {h^{\prime\prime}}}{3 \, {f}} 
        + \frac{1}{6} \, {h^{\prime}} {h^{\prime\prime}}
        + \frac{1}{3} \, {h} {h^{\prime\prime\prime}} 
        \\ &\quad\quad\quad  - \frac{5 \, {f^{\prime}}^{2} {h}^{2}}{6 \, {f}^{2} {\rho}} 
        + \frac{5 \, {f^{\prime\prime}} {h}^{2}}{3 \, {f} {\rho}} 
        + \frac{3 \, {f^{\prime}} {h} {h^{\prime}}}{{f} {\rho}} 
        + \frac{{h^{\prime}}^{2}}{2 \, {\rho}} 
        + \frac{{h} {h^{\prime\prime}}}{{\rho}} 
        - \frac{{f^{\prime}} {h}^{2}}{{f} {\rho}^{2}} 
        - \frac{3 \, {h} {h^{\prime}}}{{\rho}^{2}} 
        + \frac{4 \, {h}^{2}}{3 \, {\rho}^{3}} 
        + \frac{{f^{\prime}} {h}}{3 \, {f} {\rho}^{2}} 
        + \frac{{h^{\prime}}}{3 \, {\rho}^{2}}
    \Bigg)
    \displaybreak[0]\\[\compsep]
    \rl^4 \TC^0_0[g,\gc] 
    &= {\varphi^{\prime\prime}}\Bigg(
        -\frac{{f^{\prime}}^{2} {h}^{2}}{3 \, {f}^{2}} 
        + \frac{2 \, {f^{\prime\prime}} {h}^{2}}{3 \, {f}} 
        + \frac{{f^{\prime}} {h} {h^{\prime}}}{3 \, {f}} 
        - \frac{2 \, {f^{\prime}} {h}^{2}}{3 \, {f} {\rho}} 
        -\frac{2 \, {h} {h^{\prime}}}{3 \, {\rho}} 
        + \frac{4 \, {h}^{2}}{3 \, {\rho}^{2}} 
        - \frac{4 \, {h}}{3 \, {\rho}^{2}}
    \Bigg)  \\
    &+ {\varphi^{\prime}}\Bigg(
        \frac{4 \, {f^{\prime}}^{3} {h}^{2}}{3 \, {f}^{3}} 
        - \frac{8 \, {f^{\prime}} {f^{\prime\prime}} {h}^{2}}{3 \, {f}^{2}} 
        + \frac{4 \, {f^{\prime\prime\prime}} {h}^{2}}{3 \, {f}} 
        - \frac{3 \, {f^{\prime}}^{2} {h} {h^{\prime}}}{2 \, {f}^{2}} 
        + \frac{7 \, {f^{\prime\prime}} {h} {h^{\prime}}}{3 \, {f}} 
        + \frac{{f^{\prime}} {h^{\prime}}^{2}}{6 \, {f}} 
        + \frac{2 \, {f^{\prime}} {h} {h^{\prime\prime}}}{3 \, {f}} 
        \\ &\quad\quad\quad
        - \frac{{f^{\prime}}^{2} {h}^{2}}{3 \, {f}^{2} {\rho}} 
        + \frac{2 \, {f^{\prime\prime}} {h}^{2}}{{f} {\rho}} 
        - \frac{{h^{\prime}}^{2}}{3 \, {\rho}} 
        - \frac{4 \, {h} {h^{\prime\prime}}}{3 \, {\rho}}
         - \frac{2 \, {f^{\prime}} {h}^{2}}{{f} {\rho}^{2}} 
        + \frac{4 \, {h} {h^{\prime}}}{3 \, {\rho}^{2}} 
        + \frac{4 \, {h}^{2}}{3 \, {\rho}^{3}} 
        - \frac{2 \, {h^{\prime}}}{3 \, {\rho}^{2}} 
        - \frac{4 \, {h}}{3 \, {\rho}^{3}}
    \Bigg) \\
    & + {\varphi}\Bigg(
        -\frac{49 \, {f^{\prime}}^{4} {h}^{2}}{24 \, {f}^{4}} 
        + \frac{29 \, {f^{\prime}}^{2} {f^{\prime\prime}} {h}^{2}}{6 \, {f}^{3}} 
        - \frac{3 \, {f^{\prime\prime}}^{2} {h}^{2}}{2 \, {f}^{2}} 
        - \frac{2 \, {f^{\prime}} {f^{\prime\prime\prime}} {h}^{2}}{{f}^{2}} 
        + \frac{2 \, {f^{\prime\prime\prime\prime}} {h}^{2}}{3 \, {f}} 
        + \frac{29 \, {f^{\prime}}^{3} {h} {h^{\prime}}}{12 \, {f}^{3}} 
        \\ &\quad\quad\quad
        - \frac{9 \, {f^{\prime}} {f^{\prime\prime}} {h} {h^{\prime}}}{2 \, {f}^{2}} 
        + \frac{2 \, {f^{\prime\prime\prime}} {h} {h^{\prime}}}{{f}} 
        -\frac{3 \, {f^{\prime}}^{2} {h^{\prime}}^{2}}{8 \, {f}^{2}} 
        + \frac{{f^{\prime\prime}} {h^{\prime}}^{2}}{2 \, {f}} 
        - \frac{{f^{\prime}}^{2} {h} {h^{\prime\prime}}}{{f}^{2}} 
        + \frac{4 \, {f^{\prime\prime}} {h} {h^{\prime\prime}}}{3 \, {f}} 
        + \frac{{f^{\prime}} {h^{\prime}} {h^{\prime\prime}}}{6 \, {f}} 
        \\ &\quad\quad\quad                
        + \frac{{f^{\prime}} {h} {h^{\prime\prime\prime}}}{3 \, {f}} 
        + \frac{11 \, {f^{\prime}}^{3} {h}^{2}}{6 \, {f}^{3} {\rho}} 
        - \frac{13 \, {f^{\prime}} {f^{\prime\prime}} {h}^{2}}{3 \, {f}^{2} {\rho}} 
        + \frac{8 \, {f^{\prime\prime\prime}} {h}^{2}}{3 \, {f} {\rho}} 
        - \frac{2 \, {f^{\prime}}^{2} {h} {h^{\prime}}}{{f}^{2} {\rho}} 
        + \frac{13 \, {f^{\prime\prime}} {h} {h^{\prime}}}{3 \, {f} {\rho}} 
        + \frac{{f^{\prime}} {h^{\prime}}^{2}}{6 \, {f} {\rho}} 
        \\ &\quad\quad\quad
        + \frac{{f^{\prime}} {h} {h^{\prime\prime}}}{{f} {\rho}} 
        - \frac{{h^{\prime}} {h^{\prime\prime}}}{3 \, {\rho}} 
        - \frac{2 \, {h} {h^{\prime\prime\prime}}}{3 \, {\rho}} 
        + \frac{5 \, {f^{\prime}}^{2} {h}^{2}}{6 \, {f}^{2} {\rho}^{2}} 
        -\frac{5 \, {f^{\prime}} {h} {h^{\prime}}}{3 \, {f} {\rho}^{2}} 
        + \frac{{h^{\prime}}^{2}}{6 \, {\rho}^{2}} 
        - \frac{2 \, {h} {h^{\prime\prime}}}{3 \, {\rho}^{2}} 
        + \frac{4 \, {h} {h^{\prime}}}{3 \, {\rho}^{3}} 
        -\frac{2 \, {h}^{2}}{3 \, {\rho}^{4}} 
        + \frac{2}{3 \, {\rho}^{4}}
    \Bigg) \displaybreak[0]\\[\compsep]
    \rl^4 \TC^1_1[g,\gc] 
    &= {\varphi^{\prime}}\Bigg(
        -\frac{{f^{\prime}}^{3} {h}^{2}}{6 \, {f}^{3}} 
        + \frac{{f^{\prime}} {f^{\prime\prime}} {h}^{2}}{3 \, {f}^{2}} 
        + \frac{{f^{\prime}}^{2} {h} {h^{\prime}}}{6 \, {f}^{2}} 
        - \frac{2 \, {f^{\prime\prime}} {h}^{2}}{3 \, {f} {\rho}} 
        -\frac{2 \, {f^{\prime}} {h} {h^{\prime}}}{3 \, {f} {\rho}} 
        + \frac{4 \, {f^{\prime}} {h}^{2}}{3 \, {f} {\rho}^{2}} 
        + \frac{2 \, {h} {h^{\prime}}}{3 \, {\rho}^{2}} 
        - \frac{4 \, {h}^{2}}{3 \, {\rho}^{3}} 
        -\frac{2 \, {f^{\prime}} {h}}{3 \, {f} {\rho}^{2}} 
        + \frac{4 \, {h}}{3 \, {\rho}^{3}}
    \Bigg) \\
    & + {\varphi}\Bigg(
        \frac{7 \, {f^{\prime}}^{4} {h}^{2}}{24 \, {f}^{4}} 
        - \frac{{f^{\prime}}^{2} {f^{\prime\prime}} {h}^{2}}{2 \, {f}^{3}} 
        - \frac{{f^{\prime\prime}}^{2} {h}^{2}}{6 \, {f}^{2}} 
        + \frac{{f^{\prime}} {f^{\prime\prime\prime}} {h}^{2}}{3 \, {f}^{2}} 
        -\frac{{f^{\prime}}^{3} {h} {h^{\prime}}}{4 \, {f}^{3}} 
        + \frac{{f^{\prime}} {f^{\prime\prime}} {h} {h^{\prime}}}{3 \, {f}^{2}} 
        - \frac{{f^{\prime}}^{2} {h^{\prime}}^{2}}{24 \, {f}^{2}} 
        \\ &\quad\quad\quad
        + \frac{{f^{\prime}}^{2} {h} {h^{\prime\prime}}}{6 \, {f}^{2}} 
        -\frac{5 \, {f^{\prime}}^{3} {h}^{2}}{6 \, {f}^{3} {\rho}} 
        + \frac{2 \, {f^{\prime}} {f^{\prime\prime}} {h}^{2}}{{f}^{2} {\rho}} 
        - \frac{2 \, {f^{\prime\prime\prime}} {h}^{2}}{3 \, {f} {\rho}} 
        + \frac{2 \, {f^{\prime}}^{2} {h} {h^{\prime}}}{3 \, {f}^{2} {\rho}} 
        -\frac{2 \, {f^{\prime\prime}} {h} {h^{\prime}}}{3 \, {f} {\rho}} 
        + \frac{{f^{\prime}} {h^{\prime}}^{2}}{6 \, {f} {\rho}} 
        \\ &\quad\quad\quad
        - \frac{2 \, {f^{\prime}} {h} {h^{\prime\prime}}}{3 \, {f} {\rho}} 
        - \frac{{f^{\prime}}^{2} {h}^{2}}{6 \, {f}^{2} {\rho}^{2}} 
        -\frac{4 \, {f^{\prime\prime}} {h}^{2}}{3 \, {f} {\rho}^{2}} 
        - \frac{{f^{\prime}} {h} {h^{\prime}}}{3 \, {f} {\rho}^{2}} 
        - \frac{{h^{\prime}}^{2}}{6 \, {\rho}^{2}} 
        + \frac{2 \, {h} {h^{\prime\prime}}}{3 \, {\rho}^{2}} 
        + \frac{4 \, {f^{\prime}} {h}^{2}}{3 \, {f} {\rho}^{3}} 
        - \frac{2 \, {h}^{2}}{3 \, {\rho}^{4}} 
        + \frac{2}{3 \, {\rho}^{4}}
    \Bigg) \displaybreak[0]\\[\compsep]
    \rl^4 \TC^2_2[g,\gc] 
    &= {\varphi^{\prime\prime}}\Bigg(
        \frac{{f^{\prime}}^{2} {h}^{2}}{6 \, {f}^{2}} 
        - \frac{{f^{\prime\prime}} {h}^{2}}{3 \, {f}} 
        - \frac{{f^{\prime}} {h} {h^{\prime}}}{6 \, {f}} 
        + \frac{{f^{\prime}} {h}^{2}}{3 \, {f} {\rho}} 
        + \frac{{h} {h^{\prime}}}{3 \, {\rho}} 
        - \frac{2 \, {h}^{2}}{3 \, {\rho}^{2}} 
        + \frac{2 \, {h}}{3 \, {\rho}^{2}}
    \Bigg) \\ 
    & + {\varphi^{\prime}}\Bigg(
        -\frac{7 \, {f^{\prime}}^{3} {h}^{2}}{12 \, {f}^{3}} 
        + \frac{7 \, {f^{\prime}} {f^{\prime\prime}} {h}^{2}}{6 \, {f}^{2}} 
        - \frac{2 \, {f^{\prime\prime\prime}} {h}^{2}}{3 \, {f}} 
        + \frac{2 \, {f^{\prime}}^{2} {h} {h^{\prime}}}{3 \, {f}^{2}} 
        -\frac{7 \, {f^{\prime\prime}} {h} {h^{\prime}}}{6 \, {f}} 
        - \frac{{f^{\prime}} {h^{\prime}}^{2}}{12 \, {f}} 
        - \frac{{f^{\prime}} {h} {h^{\prime\prime}}}{3 \, {f}} 
        \\ &\quad\quad\quad
        + \frac{{f^{\prime}}^{2} {h}^{2}}{6 \, {f}^{2} {\rho}} 
        -\frac{2 \, {f^{\prime\prime}} {h}^{2}}{3 \, {f} {\rho}} 
        + \frac{{f^{\prime}} {h} {h^{\prime}}}{3 \, {f} {\rho}} 
        + \frac{{h^{\prime}}^{2}}{6 \, {\rho}} 
        + \frac{2 \, {h} {h^{\prime\prime}}}{3 \, {\rho}} 
        + \frac{{f^{\prime}} {h}^{2}}{3 \, {f} {\rho}^{2}} 
        - \frac{{h} {h^{\prime}}}{{\rho}^{2}} 
        + \frac{{f^{\prime}} {h}}{3 \, {f} {\rho}^{2}} 
        + \frac{{h^{\prime}}}{3 \, {\rho}^{2}}
    \Bigg) \\ 
    & + {\varphi}\Bigg(
        \frac{7 \, {f^{\prime}}^{4} {h}^{2}}{8 \, {f}^{4}} 
        - \frac{13 \, {f^{\prime}}^{2} {f^{\prime\prime}} {h}^{2}}{6 \, {f}^{3}} 
        + \frac{5 \, {f^{\prime\prime}}^{2} {h}^{2}}{6 \, {f}^{2}} 
        + \frac{5 \, {f^{\prime}} {f^{\prime\prime\prime}} {h}^{2}}{6 \, {f}^{2}} 
        -\frac{{f^{\prime\prime\prime\prime}} {h}^{2}}{3 \, {f}} 
        - \frac{13 \, {f^{\prime}}^{3} {h} {h^{\prime}}}{12 \, {f}^{3}} 
        \\ &\quad\quad\quad
        + \frac{25 \, {f^{\prime}} {f^{\prime\prime}} {h} {h^{\prime}}}{12 \, {f}^{2}} 
        - \frac{{f^{\prime\prime\prime}} {h} {h^{\prime}}}{{f}} 
        + \frac{5 \, {f^{\prime}}^{2} {h^{\prime}}^{2}}{24 \, {f}^{2}} 
        - \frac{{f^{\prime\prime}} {h^{\prime}}^{2}}{4 \, {f}} 
        + \frac{5 \, {f^{\prime}}^{2} {h} {h^{\prime\prime}}}{12 \, {f}^{2}} 
        - \frac{2 \, {f^{\prime\prime}} {h} {h^{\prime\prime}}}{3 \, {f}} 
        \\ &\quad\quad\quad 
        -\frac{{f^{\prime}} {h^{\prime}} {h^{\prime\prime}}}{12 \, {f}} 
        - \frac{{f^{\prime}} {h} {h^{\prime\prime\prime}}}{6 \, {f}} 
        - \frac{{f^{\prime}}^{3} {h}^{2}}{2 \, {f}^{3} {\rho}} 
        + \frac{7 \, {f^{\prime}} {f^{\prime\prime}} {h}^{2}}{6 \, {f}^{2} {\rho}} 
        -\frac{{f^{\prime\prime\prime}} {h}^{2}}{{f} {\rho}} 
        + \frac{2 \, {f^{\prime}}^{2} {h} {h^{\prime}}}{3 \, {f}^{2} {\rho}} 
        - \frac{11 \, {f^{\prime\prime}} {h} {h^{\prime}}}{6 \, {f} {\rho}} 
        - \frac{{f^{\prime}} {h^{\prime}}^{2}}{6 \, {f} {\rho}} 
        \\ &\quad\quad\quad
        -\frac{{f^{\prime}} {h} {h^{\prime\prime}}}{6 \, {f} {\rho}} 
        + \frac{{h^{\prime}} {h^{\prime\prime}}}{6 \, {\rho}} 
        + \frac{{h} {h^{\prime\prime\prime}}}{3 \, {\rho}} 
        - \frac{{f^{\prime}}^{2} {h}^{2}}{3 \, {f}^{2} {\rho}^{2}} 
        + \frac{2 \, {f^{\prime\prime}} {h}^{2}}{3 \, {f} {\rho}^{2}} 
        + \frac{{f^{\prime}} {h} {h^{\prime}}}{{f} {\rho}^{2}} 
        - \frac{2 \, {f^{\prime}} {h}^{2}}{3 \, {f} {\rho}^{3}} 
        - \frac{2 \, {h} {h^{\prime}}}{3 \, {\rho}^{3}} 
        + \frac{2 \, {h}^{2}}{3 \, {\rho}^{4}} 
        - \frac{2}{3 \, {\rho}^{4}}
    \Bigg)
\end{align*}
\end{widetext}

  \bibliography{literature}

\end{document}